\documentclass[conference, letterpaper]{IEEEtran}
\usepackage{amsmath,amssymb,amsthm,booktabs,microtype,pict2e}
\usepackage{algorithm,algpseudocode}
\usepackage[hidelinks]{hyperref}
\newtheorem{theorem}{Theorem}
\newtheorem{lemma}{Lemma}
\newtheorem{corollary}{Corollary}
\newtheorem{proposition}{Proposition}
\theoremstyle{definition}

\newcommand{\mass}[1]{\lVert #1\rVert}

\newcommand{\ind}{\mathbf 1}
\newcommand{\emptysetstate}{(0,\varnothing)}

\newcommand{\Huff}{\operatorname{Huff}}
\newcommand{\Block}{\textnormal{\textsc{Block}}}
\newcommand{\calP}{\mathcal P}
\newcommand{\tail}{W}
\newcommand{\remove}[1]{}
\usepackage{color}
\newcommand{\Sizes}{\textnormal{\textsc{Sizes}}}
\newcommand{\Groups}{\textnormal{\textsc{Groups}}}

\title{Twenty Questions with Small Sets: Optimal Strategies, a One-Bit Approximation, and Entropy Bounds}
\author{\IEEEauthorblockN{Roberto Bruno \qquad  Ugo Vaccaro} \IEEEauthorblockA{Department of Computer Science, University {of Salerno}, Fisciano (SA), Italy\\
Emails: {\tt \{rbruno, uvaccaro\}@unisa.it}}}
\date{}
\begin{document}
\maketitle\vspace{-3.3em}
\begin{abstract}
We study the problem of identifying an unknown element, drawn from a known
distribution $p$ over $n$ elements, with the minimum expected number of
membership queries, when every query can test a set of at most $k$ elements.
This problem is equivalent to building a binary tree of minimum average length
in which every internal node has at least one subtree with at most $k$ leaves.
We give an algorithm that computes an optimal tree with this property
in time $n2^{O(\tau)}$, with
$\tau=\min\{k,\sqrt n,\lceil n/k\rceil\log(k+1)\}$, which is linear when $k$
is constant,  polynomial when $k=O(\log n)$
or a constant fraction of $n$, and subexponential for
every $k$. We then
provide a linear-time approximation algorithm that builds a tree whose
average length is within one bit of the optimum. Finally, we derive bounds on
the optimal average length in terms of the Shannon entropy of $p$.
\end{abstract}

\section{Introduction}\label{sec:intro}

Identifying an unknown object by means of yes/no questions is one of the basic
problems of combinatorial search~\cite{ahlswedewegener,aigner,katona73}. In
its probabilistic version, an unknown element $X$ is drawn from a set
$S=\{s_1,\ldots,s_n\}$ according to a known probability distribution
$p=(p_1,\ldots,p_n)$, and it must be identified by adaptively asking
membership queries of the form ``is $X\in A$?'', with $A\subseteq S$, so as to
minimize the expected number of queries. Such search strategies are strictly
related to binary prefix codes~\cite{aigner,cover}: a strategy can be viewed
as a binary tree whose internal nodes are the queries and whose leaves are the
elements of $S$, the answers along the path from the root to the leaf $X\in S$ form the codeword of $X$, and the expected number of queries is the average length of the
resulting prefix code. When every subset of $S$ can be queried, searching and
coding are equivalent, since every prefix tree describes a strategy that, at
each internal node, asks whether $X$ lies below one of its two children.
Hence, an optimal strategy is given by a Huffman code for $p$, as shown by
Huffman~\cite{huffman} and, independently, by Zimmerman~\cite{zimmerman}, and
its expected number of queries lies between the Shannon entropy $H(p)$ and
$H(p)+1$~\cite{cover,gallager,shannon1948}.

When only some queries are allowed, the correspondence persists, but the
restrictions on the queries become structural constraints on the associated code trees,
which give rise to constrained versions of Huffman's problem~\cite{abrahams}.
For instance, comparison queries ``is $X$ smaller than $s_j$?'' on linearly
ordered symbols correspond to alphabetic
codes~\cite{alphabetic,gilbertmoore,hutucker}. The question of which
restricted families of queries suffice to match the performance of Huffman
codes for every distribution was studied in~\cite{dagan,filmusmehalel}. For an
arbitrary family of queries, instead, computing an optimal strategy, i.e.,
solving the binary identification problem~\cite{garey}, is
NP-hard~\cite{hyafilrivest}, even to approximate within a factor $o(\log
n)$~\cite{chakaravarthy}.

We consider what is perhaps the most natural restriction of this kind: each
query may test a set of at most $k$ elements, that is, $|A|\le k$, for a given
integer $1\le k\le n$. Tests of bounded size arise naturally in group
testing~\cite{aldridge,dorfman}, where a test reveals whether a pool of items
(e.g., blood samples) contains at least one defective item. Large pools,
however, suffer from the so-called dilution effect: a pool with few defective
samples among many non-defective ones may test negative, since the defective
samples are too diluted to be detected~\cite{hwang76}. To overcome this
effect, the size of the pools must be limited, as happens, for instance, in
screening for HIV or SARS-CoV-2 (see~\cite{gebhard} and the references
therein), and this has motivated the study of group testing with tests of
bounded size~\cite{gandikota,gebhard}. In this language, our problem is
adaptive group testing for a single defective item, with known prior
probabilities $p_1,\ldots,p_n$ and pools of at most $k$ items. In
combinatorial search, the problem has been studied mostly in the worst case:
the non-adaptive version of our problem, that is, the construction of minimum
separating systems of sets of at most $k$ elements, was posed by R\'enyi and
first studied by Katona~\cite{katona66}, followed by many others (see,
e.g.,~\cite{ahlswede08,katona02,wegener79} and the references therein), while
an optimal adaptive strategy for the worst case is given in~\cite{aigner}.

The average-case version of the problem, that is, the determination of the
minimum expected number $L_k(p)$ of queries of size at most $k$ needed to
identify $X$ for an arbitrary distribution $p$, has proved considerably
harder, and it has been explicitly mentioned as an open problem in the
literature, for instance by Katona in his survey on combinatorial
search~\cite{katona73} and by Aigner in his monograph~\cite{aigner}. To the
best of our knowledge, only special cases have been solved so far. If
$k\ge\lfloor n/2\rfloor$, the constraint is immaterial, since at every node
one can query the set of leaves below its smaller subtree, and $L_k(p)$ is
attained by a Huffman code. If $k=1$, every query has the form ``is
$X=s_i$?'', and the problem essentially reduces to the guessing problem of
Massey~\cite{massey} (see also~\cite{dsgv,mcelieceyu,tanasescu}), whose
optimal strategy queries the symbols in order of nonincreasing probability.
For the uniform distribution, an optimal strategy was given by
Aigner~\cite{aigner}, and Meng et al.~\cite{meng} extended this result to
$(q+1)$-ary queries, which partition $S$ into $q+1$ sets, all but one of size
at most $k$. For arbitrary distributions and $1<k<\lfloor n/2\rfloor$,
however, the problem has remained open.

In this paper, we address the general case. As we show in
Section~\ref{sec:model}, a tree can be realized with queries of size at
most $k$ if and only if each of its internal nodes has a child with at most
$k$ leaves; we call such trees \emph{$k$-feasible}, so that $L_k(p)$ is
the minimum average length of a $k$-feasible tree for $p$. Our main
contributions are the following.
\begin{itemize}
\item We show that a tree is $k$-feasible if and only if it has a
\emph{spine}, that is, a root-to-leaf path such that every subtree hanging
from it has at most $k$ leaves, and we bound the Kraft sum of the deepest
leaves of $k$-feasible trees (Section~\ref{sec:structure}).
\item Since $k$-feasibility depends on the shape of a tree, and not only on
the depths of its leaves, we optimize directly over shapes, by means of two
dynamic programming algorithms, \Sizes{} and \Groups{}, which build the tree
level by level along a spine. Together, they compute an optimal $k$-feasible tree in time $n2^{O(\tau)}$, with
$\tau=\min\{k,\sqrt n,\lceil n/k\rceil\log(k+1)\}$, which is linear for
constant $k$, polynomial for $k\ge\alpha n$ with $\alpha>0$ constant, and
subexponential for every $k$ (Section~\ref{sec:exact}). As argued before, many practical situations dictated that $k\lll n$,
therefore the range of values for which our algorithm is superpolynomial
seems moot.
\item We desin a linear-time algorithm, \Block{}, which splits the symbols,
sorted by nonincreasing probability, into blocks of $k$ consecutive elements,
tests the blocks one after the other, and identifies $X$ within its block by
a Huffman tree, with at most $L_k(p)+1$ queries on average
(Section~\ref{sec:block}).
\item We show that $L_k(p)$ is at least $\max\{H(p),R(p)/k\}$ and at most
twice this quantity plus two, where $R(p)=\sum_i{(i-1)p_i}$ is the expected
number of elements that precede $X$ in the sorted list $s_1,\ldots,s_n$, and
that $L_k(p)$ is at least $H(p)-H(Q)+R(Q)$ and at most this quantity plus
two, where $Q$ is the probability distribution of the blocks of \Block{}.
Using known inequalities between entropy and
guessing~\cite{dsgv,massey,mcelieceyu}, we also bound $L_k(p)$ in terms of
$H(p)$ alone; unlike in the unconstrained case, $L_k(p)$ cannot be bounded
by $H(p)$ plus a constant, since, e.g., for the uniform distribution
$H(p)=\log n$, while $L_k(p)\ge(n-1)/(2k)$ (Section~\ref{sec:entropy}).
\end{itemize}

\section{Preliminaries}\label{sec:prelim}

In this section, we fix the model and the notation,
and we recall some preliminary results. 

\subsection{The model}\label{sec:model}

Let $p=(p_1,\ldots,p_n)$ be a probability distribution over the set of elements
$S=\{s_1,\ldots,s_n\}$, where $p_i$ is the probability of the element $s_i$.
Throughout the paper, we assume that $n\geq 2$ and $p$ is ordered in a nonincreasing fashion, that is,
$p_1\ge\cdots\ge p_n$.

A \emph{binary tree} is a tree with a distinguished node, the \emph{root}, in
which every node has at most two children. A node without children is a
\emph{leaf}, and every other node is \emph{internal}. The \emph{depth} of a node
is the number of edges on the path from the root to it. The root has depth
zero. A binary tree is \emph{full} if every internal node has exactly two
children. The \emph{size} $|v|$ of a node $v$ is the number of leaves below it,
including $v$ itself if it is a leaf.

Given a full binary tree $T$
whose leaves are labeled bijectively by the elements of $S$, including the
elements of probability zero, we denote by $\ell_T(s_i)$ the depth of the leaf of
$s_i$ in $T$, for every $i\in\{1,\ldots,n\}$. Thus, the \emph{average length} of a tree $T$ for $p$ is
\begin{equation}\label{eq:avglength}
 \mathbb{E}[T]=\sum_{i=1}^np_i\,\ell_T(s_i).
\end{equation} Moreover, we say that two trees have the same
\emph{shape} if one is obtained from the other by permuting the labels of the
leaves. We identify the shape of $T$ with the unlabeled binary tree
underlying $T$.

In what follows, we consider searches in which each query may test a set of at most $k$ symbols, that is, $|A|\leq k$, for an integer $1\leq k\leq n$. This constraint can be expressed on the tree. A 
tree with such queries can be realized if and only if every internal node has a
child with at most $k$ leaves.  Indeed, at an internal node we can always
test the elements below its smaller child. Conversely, the elements below the
child corresponding to a positive answer all belong to the tested set, so this
child has size at most $k$. We call such trees, and their shapes,
\emph{$k$-feasible}. Given a probability distribution $p$ and an integer $k$,
we define the minimum expected number of queries, or equivalently the minimum
average length of a $k$-feasible tree for $p$, as
\begin{equation}\label{eq:Lk}
 L_k(p)=\min_{T}\mathbb{E}[T],
\end{equation}
where $T$ ranges over the $k$-feasible trees for $S$.

In particular, if
$k\ge\lfloor n/2\rfloor$, the smaller child of every internal node has at most
$\lfloor n/2\rfloor\le k$ leaves, and then every tree is $k$-feasible and
$L_k(p)$ is attained by a Huffman tree~\cite{huffman}.
Through the paper, we denote by $H(p)=-\sum_i p_i \log p_i$
the Shannon entropy of $p$, with $0\log 0=0$, and by $\log$ the logarithm of base two.
\subsection{The cost of a shape}\label{sec:levelcost}

For a fixed shape of a tree $T$, the best labeling, that is, the
one that minimizes the average length, is obtained by giving the most probable
elements to the shallowest leaves. As a consequence, the least average length of
a tree with a given shape depends only on the depths of its leaves, and therefore it suffices to optimize over shapes and to
label the leaves of the best shape only at the end. This
property is well known, and the next lemma, whose proof is given in Appendix~\ref{app:lem:cost}, formalizes this fact, and it also expresses the resulting average length as a sum over
the levels of the shape. To this end, for a tree $T$ and an integer $d\ge0$, we denote by $g_d(T)$ the number of
leaves of $T$ at depth at least $d$. This number depends only on the shape of
$T$. For $0\le t\le n$, we denote by
\begin{equation}\label{eq:tail}
    \tail_p(t)=\sum_{i=n-t+1}^np_i
\end{equation}
the total
probability of the $t$ least likely elements, which are
$s_{n-t+1},\ldots,s_n$ because $p_1\ge\cdots\ge p_n$, with $\tail_p(0)=0$.
\begin{lemma}\label{lem:cost}
For any  tree $T$, its the average length $\mathbb{E}[T]$ is
minimized by assigning  $s_1,\ldots,s_n$ to the leaves in order of nondecreasing
depth, that is
\begin{equation}\label{eq:cost}
 \min_{\mbox{\scriptsize \rm over all assignments of}
 \atop{\mbox{\scriptsize \rm $s_1, \ldots, s_n$ to the leaves of $T$}}} \mathbb{E}[T]= \sum_{d\ge0}\tail_p\bigl(g_{d+1}(T)\bigr).
\end{equation}
\end{lemma}

We refer to~\eqref{eq:cost} as the \emph{cost} of the shape of $T$. Moreover,
by Lemma~\ref{lem:cost}, one can see that to compute $L_k(p)$ it suffices to optimize only over the
shapes of the $k$-feasible trees.

We notice that two extreme values of $k$ can be
solved directly. Indeed, for $k=1$, every internal
node has a child of size one, that is, a leaf child. Therefore, the only shape is the one in which every internal node has a leaf child and the leaves lie at
depths $1,2,\ldots,n-1,n-1$. Then, by Lemma~\ref{lem:cost}, the element $s_i$ receives
a leaf at depth $\min\{i,n-1\}$, so $L_1(p)=\sum_ip_i\min\{i,n-1\}$. For
$k\ge\lfloor n/2\rfloor$, the smaller child of any internal node $v$ has size at
most $\lfloor|v|/2\rfloor\le\lfloor n/2\rfloor\le k$. Thus, every tree is
$k$-feasible, and $L_k(p)$ is attained by a Huffman tree~\cite{huffman}.

\subsection{Kraft's inequality}\label{sec:kraft} 
We recall Kraft's inequality \cite{kraft}, which is a necessary and sufficient
condition for the existence of a tree whose leaves have prescribed
depths.

\begin{lemma}\label{lem:kraft}
Let $\ell_1,\ldots,\ell_n$ be nonnegative integers. There exists a tree
for $S$, not necessarily full, in which the leaf of $s_i$ has depth $\ell_i$ for
every $i$, if and only if
\begin{equation}\label{eq:kraft}
 \sum_{i=1}^n2^{-\ell_i}\le1 .
\end{equation}
Moreover, if the tree is full, \eqref{eq:kraft} holds with equality.
\end{lemma}

In a tree that is not full, removing every internal node with only one
child, and connecting its child to its parent, gives a full tree in which
the depth of each leaf can only decrease. Hence, if~\eqref{eq:kraft} holds,
there is also a full tree for $S$ in which the leaf of $s_i$ has depth at
most $\ell_i$ for every $i$.

\section{Properties of $k$-feasible trees}\label{sec:structure}

In this section, we provide two structural properties of $k$-feasible trees that
are used throughout the paper. In Section~\ref{sec:spine}, we show that a tree $T$ is $k$-feasible if and only if it has a root-to-leaf path
$u_0,\ldots,u_D$ such that, for every $0\le i<D$, the subtree rooted at the
child of $u_i$ off the path has at most $k$ leaves. We call such a path a
\emph{spine} of $T$.

In Section~\ref{sec:dyadic}, we bound the Kraft sum of the deepest leaves of a
$k$-feasible tree.

\subsection{Spine decomposition}\label{sec:spine}

Let $T$ be a tree for a set $S$. A \emph{spine} of $T$ is a root-to-leaf path
$u_0,\ldots,u_D$, where $u_d$ has depth $d$, such that, for every $0\le d<D$, the
subtree rooted at the child of $u_d$, that is not on the path, has at most $k$
leaves. We call this subtree the \emph{pendant at depth $d+1$}. Thus, a
spine has one pendant at each depth $1,\ldots,D$, and the pendants together
with the leaf $u_D$ contain all the leaves of $T$. The next lemma shows that every $k$-feasible tree has a spine,
and that, conversely, every tree with a spine is $k$-feasible.
\begin{lemma}\label{lem:path}
A full tree $T$ is $k$-feasible if and only if it has a spine.
\end{lemma}
\begin{proof}
We prove the two implications separately.

Suppose first that $T$ is $k$-feasible. We build a path from the root by
moving, at each internal node, to a child with the largest number of leaves,
until we reach a leaf. At each step, the child that we do not take has at most
as many leaves as the other one. Since $T$ is $k$-feasible, one of the two
children has at most $k$ leaves. Therefore, the child that we do not take has
at most $k$ leaves as well. So, for every node of the path other than the leaf,
the subtree rooted at its child off the path has at most $k$ leaves, that is,
the path is a spine.

Suppose now that $T$ has a spine $u_0,\ldots,u_D$, and let $v$ be an internal
node of $T$. If $v$ lies on the spine, then $v=u_d$ for some $d<D$, and its child
off the spine has at most $k$ leaves by definition. Otherwise, $v$ belongs to the subtree rooted at the child of some $u_d$ off the
spine. This subtree has at most $k$ leaves and contains the subtree of $v$. Therefore, both children of $v$ have at most $k$ leaves. Hence, in both cases $v$ has a child with
at most $k$ leaves, and $T$ is $k$-feasible.
\end{proof}

\subsection{A bound on the Kraft sum of the deepest leaves}\label{sec:dyadic}

The next lemma bounds the Kraft sum of the deepest leaves of a $k$-feasible 
tree.

\begin{lemma}\label{lem:tail}
Let $T$ be a $k$-feasible tree, let $\ell_1\le\cdots\le\ell_n$ be the
depths of its leaves in nondecreasing order, and let $q=\lceil n/k\rceil$. Then, it holds that
\begin{equation}\label{eq:tail_depth}
 \sum_{i>tk}2^{-\ell_i}\le2^{-t}\qquad \text{for }0\le t<q.
\end{equation}
\end{lemma}
\begin{proof}
For a leaf $v$ of $T$, write $\ell(v)$ for its depth. We first show that a spine
$u_0,\ldots,u_D$ of $T$ has length $D\ge q-1$, so that it has a node at every
depth $t<q$. Then, we prove~\eqref{eq:tail_depth} for each $0\le t<q$, using the fact that all the
leaves, except those of the first $t$ pendants, lie below the spine node at
depth $t$.

By Lemma~\ref{lem:path}, $T$ has a spine $u_0,\ldots,u_D$, and it has $D$ pendants, one at each depth $i$ for $i\in\{1,\dots, D\}$. Moreover, its $D$ pendants have
at most $k$ leaves each and, together with the leaf $u_D$, they contain all the
$n$ leaves. Hence, it follows that $n\le Dk+1$, and, consequently that $D\ge(n-1)/k$. Since
$q=\lceil n/k\rceil\le(n-1)/k+1$, we get that $D\ge q-1$.

Now, let $0\le t<q$. Since $t\leq q-1\leq D$, the spine has a node $u_t$ at depth $t$. Let $A$ be the set of leaves of the
pendants at depths $1,\ldots,t$, so that $|A|\le tk$ because each pendant has at most $k$ leaves. The leaves not in $A$ are
exactly the leaves below the spine node $u_t$. Then, we have that
\begin{align*}
 \sum_{i>tk}2^{-\ell_i}&\stackrel{(a)}{=}1-\sum_{i\le tk}2^{-\ell_i}
 \stackrel{(b)}{\le}1-\sum_{v\in A}2^{-\ell(v)}\\
&\stackrel{(c)}{=}\sum_{v\notin A}2^{-\ell(v)}\stackrel{(d)}{=}2^{-t},
\end{align*}
where (a) and (c) follow from Kraft's equality $\sum_{i=1}^n2^{-\ell_i}=1$, (b)
holds because the $tk$ shallowest leaves give the $tk$ largest terms of this sum,
so their total is at least the total over any set of at most $tk$ leaves, such
as $A$, and (d) holds because the leaves not in $A$ are exactly the leaves below
$u_t$, and by Kraft's equality applied to the subtree rooted at $u_t$, where they
have depth $\ell(v)-t$, their terms add up to $2^{-t}$.
\end{proof}
\section{Exact Algorithms}\label{sec:exact}

In this section, we show that an optimal $k$-feasible
tree for the probability distribution $p=(p_1,\dots,p_n)$, with $p_1\geq\dots\geq p_n$, over the set $S=\{s_1,\dots,s_n\}$, can be built in time $O(n)$
for every constant $k$, in time polynomial in $n$ whenever $k=O(\log n)$ or
$k\ge\alpha n$ for a constant $\alpha>0$, and in subexponential time for every $k$. This result is summarized in
the following theorem.

\begin{theorem}\label{thm:main}
Let $p$ be a probability distribution over the set of symbols
$S=\{s_1,\ldots,s_n\}$, with $p_1\ge\cdots\ge p_n$. Then an
optimal $k$-feasible tree for $p$ can be computed in time
\begin{equation}\label{eq:main}
 n2^{O(\tau)},\quad\text{where }
 \tau=\min\Bigl\{k,\ \sqrt n,\ \Bigl\lceil\frac{n}{k}\Bigr\rceil\log(k+1)\Bigr\}.
\end{equation}
\end{theorem}

We prove the theorem by giving two top-down dynamic programming algorithms. To motivate them, we first
describe the natural recursive approach for computing $L_k(p)$. To this end,  for a nonempty
set $A\subseteq S$, let
$P(A)=\sum_{s_i\in A}p_i$, and let
\begin{align}
 F_k(A)&=\min_{T}\sum_{s_i\in A}p(s_i)\,\ell_T(s_i),\\
 \Huff(A)&=\min_{T'}\sum_{s_i\in A}p(s_i)\,\ell_{T'}(s_i),\label{eq:FkA}
\end{align}
where $T$ ranges over the $k$-feasible trees on $A$, and $T'$ over all trees on $A$. Thus, $F_k(A)$ is the minimum weighted length of a $k$-feasible tree over
the elements of $A$ with weights $p_i$, for $s_i\in A$, and $\Huff(A)$ is the minimum
weighted length of a tree over $A$, and it is attained by a Huffman tree for the
probabilities of the elements of $A$~\cite{huffman}. 
For $A=S$, $F_k(S)$ is the minimum average length of
a $k$-feasible tree, that is, $L_k(p)=F_k(S)$. 

We now describe how to compute $F_k(A)$ recursively. If $|A|\le k$,
every tree on $A$ is $k$-feasible, so that $F_k(A)=\Huff(A)$.
Otherwise, the root of a $k$-feasible tree on $A$ splits the set $A$ into two
nonempty sets, one of which, say $B$, has at most $k$ elements. As in the case
$|A|\le k$, every tree on $B$ is $k$-feasible, so the best subtree for $B$
is a Huffman tree for the probabilities of the elements of $B$, that is, $F_k(B)=\Huff(B)$. While the subtree for
the remaining subset $A\setminus B$ must again be $k$-feasible, and its least weighted length is $F_k(A\setminus B)$. Finally, the root adds one level to every
leaf, so the cost of the tree  for $A$ is $P(A)$ plus the costs of the two subtrees, and
minimizing over $B$ gives
\begin{equation}\label{eq:subset}
 F_k(A)=P(A)+\min_{\substack{B\subset A\\1\le |B|\le k}}
                \bigl\{\Huff(B)+F_k(A\setminus B)\bigr\}.
\end{equation}
The minimum in~\eqref{eq:subset} ranges over the subsets $B$ of at most $k$
elements, and the recursion is then applied to $A\setminus B$. Starting from
$A=S$, exponentially many different subsets $B$ can occur, and therefore the computation takes
exponential time. The reason is that the recurrence decides which elements go
into each subtree. By Lemma~\ref{lem:cost}, this choice is not necessary. Indeed, since once the
shape of a tree $T$ is fixed, the best way to place the elements on its
leaves is known, by Lemma~\ref{lem:cost}, we have that
\begin{equation}\label{eq:shapeopt}
 L_k(p)=\min_T \mathbb{E}[T]=\min_{T}\ \sum_{d\ge0}\tail_p\bigl(g_{d+1}(T)\bigr),
\end{equation}
where $T$ ranges over the $k$-feasible trees for $S$. The term of depth
$d$ in \eqref{eq:shapeopt} depends only on the levels $0,\ldots,d$ of $T$, since
$g_{d+1}(T)$ is $n$ minus the number of leaves of $T$ at depth at most $d$.
Suppose that we build $T$ from the root downwards and decide, level by level,
which nodes are leaves and which have two children. Then the term
$\tail_p(g_{d+1}(T))$ is determined as soon as level $d$ is completed, and later
decisions do not change it.

Both our algorithms build the tree using this top-down approach: each of them builds the tree
level by level, and at each step it checks that the partial tree built so far
can be completed to a $k$-feasible tree.  Moreover, to
make sure that the partial tree built so far can always be completed to a
$k$-feasible tree, both algorithms rely on Lemma~\ref{lem:path}. By
this lemma, to check that a tree is $k$-feasible it suffices to find a
spine, that is, a root-to-leaf path whose pendants have at most $k$ leaves
each. Hence, while building the
tree level by level, the algorithms keep track
of the spine node of each level, and require every new pendant to have at
most $k$ leaves. In this way, no other check is needed, since every other node
lies in a pendant, and consequently its subtree has at most $k$ leaves. To carry out this level-by-level construction of the tree, both algorithms describe a partial tree by a short summary of its
last level, which we call a \emph{state}, and they compute the least cost of
completing a partial tree from its state by a recurrence over the states. They differ only in the information
kept in a state. The first algorithm, which we call
\Sizes, records the \emph{size} of each node of the last level, including the
spine node, where the size of a node is the number of leaves below it. The
second one, which we call \Groups, instead gathers the pendants into groups,
each with at most $k$ leaves in total, and records, for each group, the
number of its leaves already placed and the number of its nodes on the last
level.
\subsection{First algorithm: \Sizes}\label{sec:sizes}
In this subsection, we describe the first algorithm, \Sizes{}. As anticipated
above, the algorithm computes $L_k(p)$, and consequently an optimal
$k$-feasible tree for $p$, by recursively completing a given level with
the minimum possible cost. Thus, to this end, we first define how the algorithm keeps track of a intermediate (partial) tree it constructs, and then the
recurrence relation that computes the least cost of completing a partial tree. Finally, we prove that this recurrence gives $L_k(p)$, and we
show how to compute it efficiently.

We start by describing how a partial tree is represented by \Sizes{}. The algorithm
\Sizes{} does not store a partial tree in full, but only the information
needed to complete it. In a partial tree, the levels above the last one are
already fixed, and so is their cost. Hence, a partial tree matters only through
its last level. More precisely, it suffices to know the size of each node of
the last level, that is, how many leaves each of these nodes has still to
generate, including the current deepest spine node, if any. To see this, consider a partial tree together with the part of the spine that
it contains. To complete it, we must attach below each node of the last level
a full tree with as many leaves as the size of the node. For a node off the
spine, any such tree is legal, since the node lies in a pendant and therefore
has at most $k$ leaves. For the spine node, which may have more than $k$
leaves, the attached tree must continue the spine with pendants of at most $k$
leaves. In both cases, which trees can be attached below a node depends only
on its size. Hence, two partial trees whose last levels have the same sizes,
regardless of their order, can be completed in the same ways, and the
algorithm does not need to distinguish them.

Formally, let $T$ be a $k$-feasible tree with a spine $u_0,\ldots,u_D$,
where $u_d$ has depth $d$, and recall that $|v|$ denotes the size of a node $v$,
that is, the number of leaves below it. The partial tree of $T$ down to depth
$d$ is represented by the pair $(\eta_d,M_d)$, which describes its last level.
The first component $\eta_d$ is the size of the spine node $u_d$ of
the level, that is, $\eta_d=|u_d|$ if $d\le D$, and $\eta_d=0$ if the spine has
already ended above depth $d$. The second component $M_d$ records, for every
other node of the level, how many leaves its subtree contains, that is, $M_d$ is
the multiset of the sizes $|v|$ of the nodes $v$ of depth $d$ off the spine. It
is a multiset because the order of these nodes does not matter and several of
them may have the same size. For example, the root is described by
$(n,\varnothing)$, and if the root is split into a pendant with $y$ leaves and a
spine child with $n-y$ leaves, the next level is described by the pair $(n-y,\{y\})$.

For a multiset $M$ of positive integers, we write $\mass M$ for the sum of its
elements and $M(1)$ for the number of its elements equal to one,  and for two
multisets $X$ and $Y$, we denote by $X\uplus Y$ their union, in which
multiplicities add up. For a pair
$(\eta,M)$, we denote by
\begin{equation}\label{eq:theta}
 \theta(\eta,M)=\ind_{\{\eta=1\}}+M(1)
\end{equation}
the number of leaves on the level described by $(\eta,M)$, namely the
spine node if $\eta=1$, and the $M(1)$ other nodes that must receive a single
leaf. The next lemma collects some useful properties of these pairs.

\begin{lemma}\label{lem:cut}
Let $T$ be a $k$-feasible tree with $n$ leaves, and let $u_0,\ldots,u_D$
be a spine of $T$. For $d\ge0$, let $\eta_d=|u_d|$ if $d\le D$ and $\eta_d=0$
otherwise, and let $M_d$ be the multiset of the sizes $|v|$ of the nodes $v$ of
depth $d$ off the spine. Then, for every $d\ge0$, the following properties hold:
\begin{enumerate}
\item $\eta_d+\mass{M_d}=g_d(T)\le n$, where $g_d(T)$ is the number of leaves of
$T$ at depth at least $d$, and the level at depth $d$ has $\theta(\eta_d,M_d)$
leaves.
\item Every element of $M_d$ lies in $\{1,\ldots,k\}$.
\item Every pendant has height at most $k-1$, and
$\mass{M_d}\le\beta=\min\{n,k^2\}$.
\item $T$ has height at most $n-1$.
\end{enumerate}
\end{lemma}
\begin{proof}
We prove the four properties in order.

Property~1. The subtrees of the nodes of depth $d$ are disjoint and contain
exactly the leaves of depth at least $d$. Summing the sizes of these nodes gives
$\eta_d+\mass{M_d}=g_d(T)$, which is at most $n$. A node of depth $d$ is a leaf
exactly when its size is one. This happens for the spine node when $\eta_d=1$,
and for $M_d(1)$ nodes off the spine. Therefore, by \eqref{eq:theta}, the level has
$\theta(\eta_d,M_d)$ leaves.

Property~2. An element of $M_d$ is the size $|v|$ of a node $v$ off the spine.
Such a node lies in a pendant, and its subtree is contained in this pendant,
which has at most $k$ leaves. Hence, it follows that $1\le|v|\le k$.

Property~3.Consider a root-to-leaf path with $a$ edges in a full binary tree. Each of
the $a$ internal nodes of the path has a child off the path, and the subtrees
rooted at these children are disjoint, do not contain the endpoint of the
path, and contain at least one leaf each. Thus, the tree has at least $a+1$
leaves. Applied to a pendant, which has at most $k$ leaves, this shows that
its height is at most $k-1$. The nodes counted in $M_d$ lie in pendants. One pendant is
rooted at each depth $1,\ldots,D$, and a pendant rooted at depth $j$ has nodes
only at depths $j,\ldots,j+k-1$. Consequently, at most $k$ pendants have nodes at depth
$d$. The nodes of one pendant at depth $d$ have disjoint sets of leaves, so
their sizes add up to at most $k$. Hence $\mass{M_d}\le k^2$. Moreover,
$\mass{M_d}\le n$ by Property~1.

Property~4. The argument of Property~3, applied to the whole tree, which has
$n$ leaves, shows that its height is at most $n-1$.
\end{proof}
By Lemma~\ref{lem:cost}, the cost of the shape of a $k$-feasible
tree $T$, that is, the least average length of a tree with the same shape as $T$, is
$\sum_{d\ge0}\tail_p(g_{d+1}(T))$, where the level at depth $d$ contributes
$\tail_p(g_{d+1}(T))$. Since $g_{d+1}(T)$ is the number of leaves at depth at
least $d+1$, by Property~1 of Lemma~\ref{lem:cut}, the term $\tail_p(g_{d+1}(T))$ of depth $d$ depends only on the pair $(\eta_d,M_d)$, and it satisfies
\begin{equation}
 \tail_p\bigl(g_{d+1}(T)\bigr)=c(\eta_d,M_d),
\end{equation}
where 
\begin{equation}\label{eq:gsum}
 c(\eta_d,M_d)=\tail_p\bigl(\eta_d+\lVert M_d\rVert-\theta(\eta_d,M_d)\bigr).
\end{equation}
Consequently, the cost of a level depends only on its pair $(\eta_d,M_d)$, and
we refer to $c(\eta_d,M_d)$ as the \emph{cost} associated with the pair $(\eta_d,M_d)$. Moreover,
given the sequence of pairs that describe the levels of $T$, the cost of the
shape of $T$ is
\begin{equation}\label{eq:costpairs}
 \sum_{d\ge0}\tail_p\bigl(g_{d+1}(T)\bigr)=\sum_{d\ge0}c(\eta_d,M_d).
\end{equation}

Lemma~\ref{lem:cut} also restricts the pairs that can occur when
we build a $k$-feasible tree level by level. Indeed, every level of a
$k$-feasible tree is described by a pair $(\eta,M)$ such that
$0\le\eta\le n$, $M$ is a multiset of integers in $\{1,\ldots,k\}$,
$\eta+\mass M\le n$ and $\mass M\le\beta$. We call such pairs \emph{states}.
A
$k$-feasible tree is thus described by a sequence of states, from the
root, described by $(n,\varnothing)$, to the empty level below the complete
tree, described by $\emptysetstate$, and by \eqref{eq:costpairs} the cost of its
shape is the sum of the costs of these states.

Using this notation, we can now define the recurrence of the algorithm
\Sizes{}. To this end, we first describe all the possible ways of extending
the last level of a partial $k$-feasible tree to the next level. Let
$(\eta,M)\ne\emptysetstate$ be a state, which describes the last level of a
partial $k$-feasible tree, say at depth $d$, and let $m_1,\ldots,m_t$
be the elements of $M$ larger than one, with repetitions. Recall that $\eta$
is the size of the spine node, and that $M$ contains the sizes of the other
nodes of the level. The $M(1)$ nodes off the spine of size one become leaves
of the tree at depth $d$. The remaining nodes off the spine become internal
nodes, and each of them gets two children whose sizes add up to its size.
Thus, the node of size $m_i$ gets two children of sizes $x_i$ and $m_i-x_i$,
where $1\le x_i\le\lfloor m_i/2\rfloor$. On the other hand, if $\eta=1$, the
spine node is a leaf. If $\eta\ge2$, the spine node gets two children: one of
size $y$, which becomes the root of a new pendant and therefore satisfies
$y\le k$, and one of size $\eta-y$, which continues the spine. Hence
$1\le y\le\min\{k,\eta-1\}$. We call such a choice of $x_1,\ldots,x_t$ and, if
$\eta\ge2$, of $y$ an \emph{extension} of $(\eta,M)$. Writing
$U=\biguplus_{i=1}^t\{x_i,m_i-x_i\}$, the next level is described by the pair
\begin{equation}\label{eq:split}
 (\eta',M')=\begin{cases}(0,\;U),&\eta\le1,\\(\eta-y,\;U\uplus\{y\}),&\eta\ge2.\end{cases}
\end{equation}
If $(\eta',M')$ is a state, we call it a \emph{successor} of $(\eta,M)$.
We now denote by $\mathrm{OPT}(\eta,M)$ the minimum cost of completing a
$k$-feasible tree from a level described by $(\eta,M)$, that is, the
least sum of the costs of its levels from this one downwards. Completing a level
with minimum cost amounts to paying its cost $c(\eta,M)$, which by
\eqref{eq:gsum} depends only on $(\eta,M)$, and then completing the next level
with minimum cost. Hence $\mathrm{OPT}$ is described by the following recurrence
\begin{align}\label{eq:dp1}
 \mathrm{OPT}(0,\varnothing)&=0,\notag\\
 \mathrm{OPT}(\eta,M)&=c(\eta,M)+\min_{(\eta',M')}\mathrm{OPT}(\eta',M'),
\end{align}
where the minimum is over the successors of $(\eta,M)\ne\emptysetstate$, and is
$+\infty$ if there is none. We observe that the recurrence never returns to a state already met.
Indeed, when we move to a successor, the number $\eta+\mass M$ of leaves at or
below the level decreases by the number $\theta(\eta,M)$ of leaves on the level.
If the level has no leaves, this number stays the same, but every node of the
level gets two children, so the number of nodes doubles. Since every node has at
least one leaf below it, the number of nodes is at most $\eta+\mass M\le n$, so
it cannot double indefinitely. Hence, every sequence of successors is finite,
and~\eqref{eq:dp1} determines $\mathrm{OPT}$ uniquely. The next lemma shows that the recurrence~\eqref{eq:dp1} gives $L_k(p)$.

\begin{lemma}\label{thm:sizescorrect}
Let $p$ be a probability distribution over the set
$S=\{s_1,\ldots,s_n\}$, and let $k$ be an integer with $1\le k\le n$. Then
$\mathrm{OPT}(n,\varnothing)=L_k(p)$. Moreover, following from $(n,\varnothing)$
the successors that attain the minimum in~\eqref{eq:dp1} gives the levels of an
optimal $k$-feasible prefix tree.
\end{lemma}
\begin{proof}
We prove the claim by showing that $\mathrm{OPT}(n,\varnothing)\le L_k(p)$ and
that $\mathrm{OPT}(n,\varnothing)\ge L_k(p)$.

We first show that $\mathrm{OPT}(n,\varnothing)\le L_k(p)$. Let $T$ be an
optimal $k$-feasible tree for $p$, and let $H$ be its height. Since $T$
is optimal, Lemma~\ref{lem:cost} gives $\sum_{d\ge0}\tail_p(g_{d+1}(T))=L_k(p)$.
By Lemma~\ref{lem:path}, $T$ has a spine, and let $(\eta_d,M_d)$,
for $0\le d\le H+1$, be the pairs that describe the levels of $T$. By
Lemma~\ref{lem:cut}, these pairs are states, with $(\eta_0,M_0)=(n,\varnothing)$
and $(\eta_{H+1},M_{H+1})=\emptysetstate$. Each of them, except the last, has the
next one as a successor. Indeed, let $0\le d\le H$. Every node of depth $d$ off
the spine that is not a leaf has two children, and we let $x$ be the smaller of
their sizes. If $\eta_d\ge2$, the spine node has two children: the next spine
node, of size $\eta_{d+1}$, and the root of a new pendant, of size
$y=\eta_d-\eta_{d+1}$, where $y\le k$ because the pendant has at most $k$
leaves. These numbers form an extension of $(\eta_d,M_d)$, which leads to
$(\eta_{d+1},M_{d+1})$ because the nodes of depth $d+1$ are exactly the children
of the nodes of depth $d$ that are not leaves. Therefore, the definition of $\mathrm{OPT}$ in~\eqref{eq:dp1} and~\eqref{eq:gsum} give that
\begin{align*}
 \mathrm{OPT}(\eta_d,M_d)&\le c(\eta_d,M_d)+\mathrm{OPT}(\eta_{d+1},M_{d+1})\\
 &=\tail_p\bigl(g_{d+1}(T)\bigr)+\mathrm{OPT}(\eta_{d+1},M_{d+1})
\end{align*}
for $0\le d\le H$. Starting from $\mathrm{OPT}(\eta_{H+1},M_{H+1})=0$ and going up
to $d=0$, we obtain
$\mathrm{OPT}(n,\varnothing)\le\sum_{d=0}^{H}\tail_p(g_{d+1}(T))=L_k(p)$.

We now show that $L_k(p)\le\mathrm{OPT}(n,\varnothing)$. Since $L_k(p)$ is the
least average length of a $k$-feasible tree for $p$, it suffices to show
that $\mathrm{OPT}(n,\varnothing)$ is the average length of some $k$-feasible tree. This is not immediate, because we compute $\mathrm{OPT}$ through
the recurrence, so we must check that the choices made by \eqref{eq:dp1} build
a valid tree. By the inequality just proved, $\mathrm{OPT}(n,\varnothing)\le
L_k(p)$ is finite. Starting from $(n,\varnothing)$, we move each time to a
successor that attains the minimum in \eqref{eq:dp1}. Each state reached has a
finite value, so if it is not $\emptysetstate$, it has a successor, since
otherwise its value would be $+\infty$. Moreover, the recurrence never returns
to a state already met, so this process stops, and it stops at
$\emptysetstate$. We thus obtain states
$(n,\varnothing)=\xi_0,\xi_1,\ldots,\xi_L=\emptysetstate$ with
$\mathrm{OPT}(\xi_d)=c(\xi_d)+\mathrm{OPT}(\xi_{d+1})$ for $d<L$. Summing these
equalities gives $\mathrm{OPT}(n,\varnothing)=\sum_{d<L}c(\xi_d)$.

We build a tree whose levels are described by $\xi_0,\ldots,\xi_L$. We start with
a root, on the spine, of size $n$. At each depth $d<L$, we
apply the extension that leads from $\xi_d$ to $\xi_{d+1}$, and the nodes of size one become leaves. By \eqref{eq:split}, the new level is
described by $\xi_{d+1}$, and the construction stops at depth $L$ because
$\xi_L=\emptysetstate$.  We claim that, in the resulting tree, every node at depth $d$ has
exactly as many leaves below it as the size assigned to it by $\xi_d$. This holds for the leaves, whose assigned size is one, and it follows for the
other nodes by going up the tree, because the sizes assigned to the two
children of a node add up to the size assigned to the node. Hence, the tree has $n$ leaves. The spine nodes
form a path from the root to a leaf, and every pendant created along it has
$y\le k$ leaves, so the tree is $k$-feasible by Lemma~\ref{lem:path}, and its levels
are described by $\xi_0,\ldots,\xi_L$. By~\eqref{eq:gsum} and
Lemma~\ref{lem:cost}, assigning the symbols to its leaves in order of
nondecreasing depth, we obtain a tree of average length
$\sum_{d<L}c(\xi_d)=\mathrm{OPT}(n,\varnothing)$. Hence, by the definition of $L_k$ in~\eqref{eq:Lk}, we get that
$L_k(p)\le\mathrm{OPT}(n,\varnothing)$. Together with the first inequality, this gives $\mathrm{OPT}(n,\varnothing)=L_k(p)$. Thus, the tree built from the successors that attain the minimum is
optimal.
\end{proof}

It remains to compute $\mathrm{OPT}(n,\varnothing)$ efficiently. The algorithm
\Sizes{}, whose pseudocode is given in Algorithm~\ref{alg:sizes}, evaluates
the recurrence~\eqref{eq:dp1} by a dynamic programming approach, that is, it
computes the value of each state the first time it is needed and stores it in
a table, so that every state is evaluated only once.
The recursion terminates, since, as shown above,~\eqref{eq:dp1} never returns to
a state already met. The only delicate point is the generation of the
successors of a state $(\eta,M)$. Indeed, a node that must receive $m_i$ leaves
can be split in $\lfloor m_i/2\rfloor$ ways, so the number of combinations of
the choices $x_1,\ldots,x_t$ is the product of these numbers, and trying all of
them separately could take time exponential in $t$. However, many combinations
give the same multiset $U$ in~\eqref{eq:split}. The algorithm therefore builds
the set $\mathcal U$ of the possible multisets $U$ one element of $M$ at a time,
and removes repetitions after each step. To do so efficiently, it represents
each multiset by the sorted list of its elements, so that equal multisets have
the same representation, and it stores $\mathcal U$ as a balanced search tree
ordered lexicographically. In this way, before inserting a new multiset, it can
check efficiently whether the multiset is already present. Moreover, for each state, the algorithm records a successor that attains the
minimum, together with an extension leading to it, so that an optimal tree
can be rebuilt at the end of the execution. The value $y$ of the extension is
determined by the successor $(\eta',M')$, since $y=\eta-\eta'$ when
$\eta\ge2$. The values $x_1,\ldots,x_t$, instead, are not, since a multiset
$U$ of $\mathcal U$ does not say how the nodes of sizes $m_1,\ldots,m_t$ were
split to obtain it. To recover them, when the algorithm inserts a new multiset
$U'=U\uplus\{x,m_i-x\}$ into $\mathcal U'$, it stores with $U'$ the multiset
$U$ and the value $x$. In this way, starting from the multiset of the chosen
successor, the algorithm finds $x_t$ and the multiset from which it was
obtained, and, repeating this step, it finds $x_{t-1},\ldots,x_1$.

\begin{algorithm}
\small
\caption{The algorithm \Sizes}\label{alg:sizes}
\begin{algorithmic}[1]
\Procedure{Sizes}{$p_1,\ldots,p_n$, $k$}
 \State $\beta\gets\min\{n,k^2\}$
 \State $\tail(0)\gets0$
 \For{$t=1,\ldots,n$} \State $\tail(t)\gets\tail(t-1)+p_{n-t+1}$ \EndFor
 \State $\mathit{Tab},\mathit{Next}\gets$ empty tables
 \State \Return $\Call{Opt}{n,\varnothing}$
\EndProcedure
\Statex
\Function{Opt}{$\eta,M$}
 \If{$\mathit{Tab}[\eta,M]$ is defined} \Return $\mathit{Tab}[\eta,M]$ \EndIf
 \If{$(\eta,M)=\emptysetstate$} \State $v\gets0$
 \Else
  \State $m_1,\ldots,m_t\gets$ the elements of $M$ above one
  \State $\mathcal U\gets\{\varnothing\}$
  \For{$i=1,\ldots,t$}\label{ln:loopU}
   \State $\mathcal U'\gets\varnothing$
   \ForAll{$U\in\mathcal U$, $x\in\{1,\ldots,\lfloor m_i/2\rfloor\}$}
    \State $U'\gets U\uplus\{x,m_i-x\}$
    \If{$U'\notin\mathcal U'$}\label{ln:member}
     \State insert $U'$ into $\mathcal U'$
     \State store $U$ and $x$ with $U'$
    \EndIf
   \EndFor
   \State $\mathcal U\gets\mathcal U'$
  \EndFor
  \If{$\eta\le1$}
   \State $\mathcal C\gets\{(0,U):U\in\mathcal U\}$
  \Else
   \State $Y\gets\{1,\ldots,\min\{k,\eta-1\}\}$
   \State $\mathcal C\gets\{(\eta-y,\,U\uplus\{y\}):U\in\mathcal U,\ y\in Y\}$
  \EndIf
  \State $v\gets+\infty$
  \ForAll{$(\eta',M')\in\mathcal C$ with $\mass{M'}\le\beta$}\label{ln:loopC}
   \State $\mathit{val}\gets\Call{Opt}{\eta',M'}$
   \If{$\mathit{val}<v$}
    \State $v\gets\mathit{val}$
    \State $\mathit{Next}[\eta,M]\gets(\eta',M')$
    \State store the $x_i$ and $y$ giving $(\eta',M')$
   \EndIf
  \EndFor
  \State $v\gets c(\eta,M)+v$
 \EndIf
 \State $\mathit{Tab}[\eta,M]\gets v$
 \State \Return $v$
\EndFunction
\end{algorithmic}
\end{algorithm}

Since every state is evaluated only once, and its successors are generated
without repetitions, the running time of \Sizes{} depends mainly on the
number of states. Since a state is a pair $(\eta,M)$ with $0\le\eta\le n$ and
$\mass M\le\beta$, the number of states depends on how many multisets of
positive integers have sum at most $\beta$. For an integer $N\ge0$, we denote
by $\calP(N)$ the number of multisets of positive integers with sum at most
$N$, the empty multiset included. The next lemma bounds the number of states.

\begin{lemma}\label{lem:partition}
The number of states of \Sizes{} (Algorithm~\ref{alg:sizes}) is at most
$(n+1)\,\calP(\beta)\le(n+1)(\beta+1)\,e^{\pi\sqrt{2\beta/3}}$.
\end{lemma}
\begin{proof}
We first count the states, and then we bound $\calP(\beta)$. A state $(\eta,M)$
has $0\le\eta\le n$ and $\mass M\le\beta$, so there are at most $n+1$ choices for
$\eta$ and at most $\calP(\beta)$ choices for $M$. Hence, the number of
states is at most $(n+1)\,\calP(\beta)$.

It remains to show that $\calP(\beta)\le(\beta+1)\,e^{\pi\sqrt{2\beta/3}}$. To this end, we note that a multiset of positive integers with sum $j$ is an
\emph{integer partition} of $j$, that is, a way of writing $j$ as a sum of
positive integers regardless of their order. Hence, if $\mathrm{part}(j)$
denotes the number of integer partitions of $j$, then
$\calP(\beta)=\sum_{j=0}^{\beta}\mathrm{part}(j)$. Moreover,
$\mathrm{part}(j)\le e^{\pi\sqrt{2j/3}}$ for every $j\ge0$. For $j\ge1$ this follows from
\cite[Theorem~14.5]{apostol}, which is a weak form of the Hardy--Ramanujan
estimate \cite{hardyramanujan}, and for $j=0$ it holds because the only integer
partition of $0$ is the empty one. Therefore, we have that
\begin{align*}
 \calP(\beta)=\sum_{j=0}^{\beta}\mathrm{part}(j)
 \le\sum_{j=0}^{\beta}e^{\pi\sqrt{2j/3}}
 \le(\beta+1)\,e^{\pi\sqrt{2\beta/3}},
\end{align*}
where the last inequality holds because each of the $\beta+1$ terms is at most
$e^{\pi\sqrt{2\beta/3}}$.
\end{proof}

The next theorem summarizes the correctness and the running time of \Sizes{} (Algorithm~\ref{alg:sizes}).

\begin{theorem}\label{thm:sizes}
Let $p$ be a probability distribution over the set
$S=\{s_1,\ldots,s_n\}$, with $p_1\ge\cdots\ge p_n$, and let $k$
be an integer with $1\le k\le n$. Then, the algorithm \Sizes{} (Algorithm~\ref{alg:sizes}) computes $L_k(p)$, and an optimal $k$-feasible
tree for $p$, in time $n2^{O(\min\{k,\sqrt n\})}$. In particular, the time
is $O(n)$ for every constant $k$.
\end{theorem}
\begin{proof}
We first prove that the algorithm is correct, that is, that it computes
$L_k(p)$. The function \textsc{Opt} of Algorithm~\ref{alg:sizes} computes the
right-hand side of \eqref{eq:dp1}. Indeed, by induction on $i$, after
considering $m_1,\ldots,m_i$ the set $\mathcal U$ contains exactly the distinct
multisets $\biguplus_{j\le i}\{x_j,m_j-x_j\}$ with
$1\le x_j\le\lfloor m_j/2\rfloor$. Consequently, at the end, $\mathcal U$
contains all the multisets $U$ of~\eqref{eq:split}, and the pairs of
$\mathcal C$ with $\mass{M'}\le\beta$ are exactly the successors of $(\eta,M)$.
Moreover, as observed above, the recursion terminates and every state is
evaluated once. Hence, the call on $(n,\varnothing)$ returns
$\mathrm{OPT}(n,\varnothing)$, which is $L_k(p)$ by
Lemma~\ref{thm:sizescorrect}.

We now bound the running time. The running time of the algorithm is given by the number of states times
the time needed to evaluate a single state. By Lemma~\ref{lem:partition}, there are at most
$(n+1)\calP(\beta)$ states, where we recall that $\beta=\min\{n,k^2\}$. Note that
$k\le\beta$, since $k\le n$ and $k\le k^2$.  We show that each state can be
evaluated in $O(\beta^{7/2}\calP(\beta))$ time.

Let
$(\eta,M)$ be a state. By the definition of a state, the elements of $M$ lie
in $\{1,\ldots,k\}$ and $\mass M\le\beta$. We first recall the cost of the basic
operations. The multisets in $\mathcal U$ and the multisets of the states have
sum at most $\beta$, and the multiset $M'$ of a pair of $\mathcal C$ has sum at
most $\beta+k\le2\beta$. Since every multiset contains positive integers, it
follows that every multiset handled by the algorithm has at most $2\beta$
elements. Thus, by storing each multiset as a sorted list, it is built or
compared with another one in $O(\beta)$ time. Moreover, the table
$\mathit{Tab}$, which stores the value of each evaluated state, can be implemented
as an array indexed by $\eta\in\{0,\ldots,n\}$, whose entry for $\eta$ is a
balanced search tree containing the evaluated states $(\eta,M)$, ordered
lexicographically by $M$. Similarly, the collection $\mathcal U$ can be stored as a balanced search
tree ordered lexicographically. In this way, since each of these trees contains distinct multisets
with sum at most $\beta$, and $\calP(\beta)$ is the number of all such
multisets, we have that a membership test,
an insertion or a lookup makes $O(\log\calP(\beta))$ comparisons of multisets,
and therefore takes $O(\beta\log\calP(\beta))=O(\beta^{3/2})$ time, since
$\log\calP(\beta)=O(\sqrt\beta)$ by Lemma~\ref{lem:partition}.

Having defined the cost of the single operations, let us now evaluate the
overall complexity. The loop at line~\ref{ln:loopU} makes $t\le\beta/2$
iterations. This holds since each of the $t$ elements of $M$ larger than one is
at least $2$, and therefore $2t\le\mass M\le\beta$, that is, $t\le\beta/2$. In
each iteration, $U$ ranges over the at most $\calP(\beta)$ multisets of
$\mathcal U$, and $x$ takes at most $\lfloor m_i/2\rfloor\le k\le\beta$ values,
since $m_i\le k$. For each pair $(U,x)$, building $U'$ and the test and
insertion at line~\ref{ln:member} take $O(\beta^{3/2})$ time. Hence, this loop
takes $O(\beta\cdot\calP(\beta)\cdot\beta\cdot\beta^{3/2})=
O(\beta^{7/2}\calP(\beta))$ time. The loop at line~\ref{ln:loopC} ranges over the
pairs of $\mathcal C$, which are at most $k\,\calP(\beta)\le\beta\,\calP(\beta)$,
one for each multiset of $\mathcal U$ and each value of $y$. In each iteration,
the test $\mass{M'}\le\beta$ and the update of $\mathit{Next}$ take $O(\beta)$
time, and the lookup in $\mathit{Tab}$ takes $O(\beta^{3/2})$ time, since it is a
lookup in the tree of $\mathit{Tab}$ corresponding to $\eta'$, which has at most
$\calP(\beta)$ multisets as shown above. Hence this loop takes
$O(\beta^{5/2}\calP(\beta))$ time, and evaluating $(\eta,M)$ takes
$O(\beta^{7/2}\calP(\beta))$ time in total.

Multiplying by the number of states, evaluating all the states takes
\begin{equation}\label{eq:rectime}
 (n+1)\,\calP(\beta)\cdot O\bigl(\beta^{7/2}\calP(\beta)\bigr)
 =O\bigl(n\beta^{4}\calP(\beta)^2\bigr)
\end{equation}
time, since $n+1\le2n$ and $\beta^{7/2}\le\beta^4$.

Besides evaluating the states, the algorithm also computes the values
$\tail(0),\ldots,\tail(n)$ in $O(n)$ time, and it builds an optimal tree by
following the recorded successors from $(n,\varnothing)$. By Property~4 of
Lemma~\ref{lem:cut}, the tree has at most $n$ levels, so this visits at most
$n+1$ states. For each of them, the algorithm recovers the recorded extension by
following the pointers, in $O(\beta)$ time. It then gives the nodes of the
current level their children, after grouping the nodes off the spine by the
number of leaves that they must receive, which is at most $k\le\beta$. Since
the tree has $2n-1$ nodes, building it takes $O(n\beta)$ time in total. Labeling
the leaves as in Lemma~\ref{lem:cost} takes $O(n)$ time, by a bucket sort on
their depths, which are at most $n-1$. These terms are dominated by the time
\eqref{eq:rectime} needed to evaluate the states, so the total running time is
$O(n\beta^4\calP(\beta)^2)$.

Finally, we express this bound in terms of $n$ and $k$. Since
$\log\beta\le2\sqrt\beta$ for $\beta\ge1$, we have
$\beta^4=2^{4\log\beta}\le2^{8\sqrt\beta}$. By Lemma~\ref{lem:partition},
$\calP(\beta)\le(\beta+1)\,e^{\pi\sqrt{2\beta/3}}$. The factor $\beta+1$ does not
change the order of growth, since $\beta+1=2^{\log(\beta+1)}\le2^{2\sqrt\beta}$
for $\beta\ge1$, and $e^{\pi\sqrt{2\beta/3}}=2^{(\pi\sqrt{2/3}\,\log e)\sqrt\beta}$.
Hence $\calP(\beta)=2^{O(\sqrt\beta)}$, and
\begin{equation*}
 n\beta^4\calP(\beta)^2=n\,2^{O(\sqrt\beta)}=n\,2^{O(\min\{k,\sqrt n\})},
\end{equation*}
since $\sqrt\beta=\min\{\sqrt n,k\}$. In particular, if $k$ is a constant, then
$\beta\le k^2$ is a constant as well, and the running time is $O(n)$.
\end{proof}

\subsection{Second algorithm: \Groups}\label{sec:groups}
In this subsection, we describe the second algorithm, \Groups{}. When $k$ is a
constant fraction of $n$, the multisets $M$ in the states of the algorithm
\Sizes{} can have sum of order $n$, and Theorem~\ref{thm:sizes} only
guarantees time $n2^{O(\sqrt n)}$. To obtain a faster algorithm in this
case, \Groups{} builds the tree level by level and recursively completes each
level with the minimum possible cost, as \Sizes{} does, but it proceeds in a
different way. When \Sizes{} creates a node, it fixes its size, that is, the
number of leaves of its subtree. In this way, a new pendant has at most $k$
leaves by construction, and a node becomes a leaf exactly when its size is
one. The algorithm \Groups{}, instead, does not fix the sizes, but only
decides, at each level, which nodes become leaves and which ones get two
children. Consequently, the number of leaves of a pendant is not known when
the pendant is created, and the bound on the maximum size $k$ must be
checked along the way.

To this end, consider, for a pendant and a level, the number of its leaves
above the level plus the number of its nodes on the level. When we pass to
the next level, this number stays the same if a node becomes a leaf, and
increases by one if a node gets two children. Moreover, once the pendant is
complete, it equals the number of its leaves. Hence, the pendant has at most
$k$ leaves if and only if this number is at most $k$ at every level. By Lemma~\ref{lem:cut}, up to $k$ pendants can have nodes on a given level,
so keeping these two numbers for every pendant would give a number of states
exponential in $k$, which is too large precisely when $k$ is a constant
fraction of $n$. Thus, \Groups{} uses a coarser representation, that is, it
assigns every new pendant to one of a few groups, and keeps the same two
numbers for each group as a whole. This guarantees that, if a group satisfies
the bound on the number of leaves, then all the pendants in it have at most
$k$ leaves.

As for \Sizes{}, we first define the states of \Groups{}, that is, how the
algorithm keeps track of a partial tree, and then the recurrence that computes
the least cost of completing a partial tree from its state. Finally, we prove
that this recurrence gives $L_k(p)$, and we show how to compute it
efficiently. Throughout this subsection, let $q=\lceil n/k\rceil$ and
$r=2q-1$. The next lemma shows that the pendants of every $k$-feasible
tree can always be partitioned into at most $r$ groups, each with at most $k$
leaves.

\begin{lemma}\label{lem:group}
Let $T$ be a $k$-feasible tree with $n$ leaves, and let $u_0,\ldots,u_D$
be a spine of $T$. Then the pendants of this spine can be assigned to $r$
groups, some possibly empty, so that each group contains at most $k$ leaves in
total.
\end{lemma}
\begin{proof}
We prove the claim by building the groups greedily and then counting them. We
read the pendants in order along the spine. Each pendant has at most $k$ leaves,
and together they have $n-1$ leaves, since the spine ends at the remaining leaf
$u_D$. We put consecutive pendants into the current group until the next pendant
would make it exceed $k$ leaves, and then we open a new group. When a group is
closed, the first pendant of the next group did not fit into it. So the leaves
of any two consecutive groups add up to more than $k$. Suppose, for a
contradiction, that at least $2q$ groups are opened, and number them
$G_1,G_2,\ldots$ in the order in which they are opened. Then the groups
$G_1,\ldots,G_{2q}$ form $q$ disjoint pairs $(G_1,G_2),(G_3,G_4),\ldots,
(G_{2q-1},G_{2q})$ of consecutive groups. Since the leaves of each pair add up to
more than $k$, these groups together contain more than $qk$ leaves. Since
$q=\lceil n/k\rceil\ge n/k$, we have that $qk\ge n$. Thus, these groups contain
more than $n$ leaves, and this contradicts the fact that the pendants have $n-1$
leaves in total. Hence, at most $2q-1=r$ groups can be used.
\end{proof}

We can now formally describe how the algorithm \Groups{} represents a partial tree. As
in \Sizes{}, only the last level of a partial tree matters. The algorithm \Groups{}
builds the tree and the assignment of the pendants to groups at the same time,
by choosing the group of each pendant when the pendant is created. More formally, let $T$ be a $k$-feasible tree with $n$
leaves, let $u_0,\ldots,u_D$ be a spine of $T$, and assign its pendants to the
groups $1,\ldots,r$. We say that the assignment is \emph{valid} if every group
has at most $k$ leaves, and that a node off the spine belongs to the group of
its pendant. The partial tree of $T$ down to depth $d$ is represented by the
triple $(\sigma_d,f_d,b_d)$, which describes its last level, as follows. The bit $\sigma_d$
says whether the level contains a spine node, that is, $\sigma_d=1$ if $d\le D$, so that the
spine can still create new pendants, and $\sigma_d=0$ if the spine has
already ended in a leaf above the level. The vector $f_d=(f_d(1),\ldots,f_d(r))$ records, for
every group $c$, the number $f_d(c)$ of leaves of group $c$ already placed, that
is, at depth less than $d$. The vector $b_d=(b_d(1),\ldots,b_d(r))$ records, for
every group $c$, the number $b_d(c)$ of nodes of group $c$ at depth $d$, each of which will generate at least one leaf of group $c$. For
example, the root is described by $(1,\mathbf 0,\mathbf 0)$, where
$\mathbf 0=(0,\ldots,0)$ denotes the zero vector of length $r$, and the empty
level below a complete tree is described by $(0,f,\mathbf 0)$, where $f(c)$ is
the number of leaves of group $c$ in the whole tree. For $\sigma\in\{0,1\}$ and
a vector $f=(f(1),\ldots,f(r))$, we define
\begin{equation}\label{eq:emitted}
 E(\sigma,f)=1-\sigma+\sum_{c=1}^rf(c).
\end{equation}
For a level described by $(\sigma,f,b)$, the sum $\sum_cf(c)$ counts the
leaves of all the groups already placed, and $1-\sigma$ is one exactly when
the spine has already ended in a leaf. Hence $E(\sigma,f)$ is the number of
leaves already placed. The next lemma states this fact, together with other
useful properties of these triples.

\begin{lemma}\label{lem:levels2}
Let $T$ be a $k$-feasible tree with $n$ leaves, and let $u_0,\ldots,u_D$
be a spine of $T$ with a valid assignment of its pendants to the groups
$1,\ldots,r$. For $d\ge0$, let $(\sigma_d,f_d,b_d)$ be the triple defined above representing the level at depth $d$ of $T$.
Then, for every $d\ge0$, the following properties hold:
\begin{enumerate}
\item $E(\sigma_d,f_d)$ is the number of leaves of $T$ at depth less than $d$,
so that $g_d(T)=n-E(\sigma_d,f_d)$, where $g_d(T)$ is the number of leaves of
$T$ at depth at least $d$.
\item $f_d(c)+b_d(c)\le k$ for every group $c$.
\item $1+\sum_{c=1}^r\bigl(f_d(c)+b_d(c)\bigr)\le n$.
\end{enumerate}
\end{lemma}
\begin{proof}
We prove the three properties in order.

Property~1. The leaves of $T$ are the leaves off the spine, each of which belongs
to a group, and the last spine node $u_D$. The leaves off the spine at depth less
than $d$ are counted by $\sum_cf_d(c)$. The leaf $u_D$ has depth less than $d$
exactly when $d>D$, that is, when $\sigma_d=0$, and it is counted by
$1-\sigma_d$.

Property~2. Each of the $b_d(c)$ nodes of group $c$ at depth $d$ has at least
one leaf below it, which belongs to group $c$ and has depth at least $d$. These
leaves are distinct, because the subtrees of the nodes of depth $d$ are
disjoint, and they are distinct from the $f_d(c)$ leaves of group $c$ at depth
less than $d$. Hence $f_d(c)+b_d(c)$ is at most the number of leaves of group
$c$, which is at most $k$ because the assignment is valid.

Property~3. The same argument, applied to all groups together, shows that
$\sum_c(f_d(c)+b_d(c))$ is at most the number of leaves off the spine, which is
$n-1$.
\end{proof}

By Lemma~\ref{lem:levels2}, every level of a $k$-feasible tree with a
valid assignment is described by a triple $(\sigma,f,b)$, with
$\sigma\in\{0,1\}$ and $f,b\in\{0,\ldots,k\}^r$, such that
\begin{align}
 f(c)+b(c)&\le k\quad \text{for }1\le c\le r,\\ 1+\sum_{c=1}^r\bigl(f(c)+b(c)\bigr)&\le n .\label{eq:budget}
\end{align}
We call such triples \emph{states} of the algorithm \Groups{}. 
Moreover, we say that a state with $\sigma=0$ and $b=\mathbf 0$  is
\emph{terminal}, since it describes a level without internal nodes.

Using this notation, we can now define the recurrence of the algorithm
\Groups{}. To this end, we first describe all the possible ways of extending
the last level of a partial $k$-feasible tree to the next level. 
Let $(\sigma,f,b)$ be a state that is not terminal, which
describes the last level of a partial $k$-feasible tree, say at depth
$d$. Unlike in \Sizes{}, an extension only decides which nodes of the
level are leaves, without fixing how many leaves the other nodes will receive.
Thus, for every group $c$, we choose the number $x(c)$, with $0\le x(c)\le b(c)$, of
nodes of group $c$ that get two children, and the other $b(c)-x(c)$ nodes become
leaves. If $\sigma=1$, we also choose an option $o$ for the spine node. Either
$o=\mathrm{stop}$, and the spine node becomes a leaf, so that the spine ends, or $o$ is a group
$j\in\{1,\ldots,r\}$, and the spine node gets two children: a spine child,
and the root of a new pendant, which is assigned to the group $j$. If $\sigma=0$, the only option is $o=\mathrm{stop}$. We call such a choice
of $x=(x(1),\ldots,x(r))$ and $o$ an \emph{extension} of $(\sigma,f,b)$. The
next level is described by the triple $(\sigma',f',b')$ given by
\begin{align}\label{eq:groupstep}
 \sigma'&=\ind_{\{o\ne\mathrm{stop}\}},\nonumber\\f'(c)&=f(c)+b(c)-x(c),\nonumber\\
 b'(c)&=2x(c)+\ind_{\{o=c\}}\quad\text{for }1\le c\le r.
\end{align}
Indeed, the spine reaches the next level exactly when the spine node gets a
spine child. The leaves of group $c$ already placed are the old ones plus the
$b(c)-x(c)$ nodes that become leaves. Finally, the nodes of group $c$ on the
next level are the two children of each of the $x(c)$ nodes that get two
children, plus the root of the new pendant, if it is assigned to $c$. 
If $(\sigma',f',b')$ is a state, we call it a \emph{successor} of
$(\sigma,f,b)$. Moreover, by Property~1 of Lemma~\ref{lem:levels2}, the leaves at depth at
most $d$ are $E(\sigma',f')$, so the level at depth $d$ costs
$\tail_p(n-E(\sigma',f'))$. Unlike in \Sizes{}, this cost depends on the
extension, because the extension decides which nodes of the level are leaves.

We now can define by $\mathrm{OPT}'(\sigma,f,b)$ the minimum cost of completing a
$k$-feasible tree from a level described by $(\sigma,f,b)$, that is, the
least sum of the costs of its levels from this one downwards. As for the first
algorithm, completing a level with minimum cost amounts to paying its cost and
then completing the next level with minimum cost, where now the cost of the
level depends on the chosen successor. Hence $\mathrm{OPT}'$ is described by the
following recurrence
\remove{
\begin{equation}\label{eq:dp2}
 \mathrm{OPT}'(\sigma,f,b)=\begin{cases}
 0,&\text{if }\sigma=0,\ b=\mathbf 0\text{ and }E(\sigma,f)=n,\\
 +\infty,&\text{if }\sigma=0,\ b=\mathbf 0\text{ and }E(\sigma,f)\ne n,\\
 \displaystyle\min_{(\sigma',f',b')}\Bigl\{\tail\bigl(n-E(\sigma',f')\bigr)\\\quad
 +\mathrm{OPT}'(\sigma',f',b')\Bigr\},&\text{otherwise},
 \end{cases}
\end{equation}}
\begin{align}
 \mathrm{OPT}'(\sigma,f,b)=\min_{(\sigma',f',b')}\Bigl\{&\tail_p\bigl(n-E(\sigma',f')\bigr)\notag\\
 &+\mathrm{OPT}'(\sigma',f',b')\Bigr\},\label{eq:dp2}
\end{align}
where the minimum is over the successors of $(\sigma,f,b)$, and is $+\infty$ if
there is none. For a terminal state, which describes a complete tree, we set
$\mathrm{OPT}'(0,f,\mathbf 0)=0$ if $E(0,f)=n$, that is, if the tree has
exactly $n$ leaves, and $\mathrm{OPT}'(0,f,\mathbf 0)=+\infty$ otherwise.
As for \Sizes{}, the recurrence never returns to a state already met.
Indeed, when we move to a successor, the number $n-E(\sigma,f)$ of leaves at or
below the level decreases by the number of leaves of the level. If the level has
no leaves, this number stays the same, but every node of the level gets two
children, so the number $\sigma+\sum_cb(c)$ of nodes doubles. By
\eqref{eq:budget}, the number of nodes is at most $n-E(\sigma,f)\le n$, so it
cannot double indefinitely. Hence, every sequence of successors is finite, and
\eqref{eq:dp2} determines $\mathrm{OPT}'$ uniquely. Moreover, the next lemma
shows that $\mathrm{OPT}'(1,\mathbf 0,\mathbf 0)=L_k(p)$.

\begin{lemma}\label{thm:groupscorrect}
Let $p$ be a probability distribution over the set
$S=\{s_1,\ldots,s_n\}$, and let $k$ be an integer with $1\le k\le n$. Then
$\mathrm{OPT}'(1,\mathbf 0,\mathbf 0)=L_k(p)$. Moreover, following from
$(1,\mathbf 0,\mathbf 0)$ the successors that attain the minimum
in~\eqref{eq:dp2} gives the levels of an optimal $k$-feasible tree.
\end{lemma}
\begin{proof}
We prove the claim by showing that $\mathrm{OPT}'(1,\mathbf 0,\mathbf 0)\le
L_k(p)$ and that $\mathrm{OPT}'(1,\mathbf 0,\mathbf 0)\ge L_k(p)$.

We first show that $\mathrm{OPT}'(1,\mathbf 0,\mathbf 0)\le L_k(p)$. Let $T$ be
an optimal $k$-feasible tree for $p$, and let $H$ be its height. Since
$T$ is optimal, Lemma~\ref{lem:cost} gives
$\sum_{d\ge0}\tail_p(g_{d+1}(T))=L_k(p)$. By Lemmas~\ref{lem:path}
and~\ref{lem:group}, $T$ has a spine with a valid assignment of its pendants to
the groups $1,\ldots,r$, and we let $(\sigma_d,f_d,b_d)$, for $0\le d\le H+1$,
be the triples that describe the levels of $T$ with respect to this spine and
this assignment. By Lemma~\ref{lem:levels2}, these triples are states. The first
one is $(1,\mathbf 0,\mathbf 0)$, because the root is the only node at depth $0$
and lies on the spine. The last one is terminal with $E(\sigma_{H+1},f_{H+1})=n$, 
because there are no
nodes at depth $H+1$ and all the leaves lie above. Each of them, except the last,
has the next one as a successor. Indeed, let $0\le d\le H$, let $x(c)$ be the
number of internal nodes of group $c$ at depth $d$, and let $o$ be the group of
the new pendant at depth $d+1$ if the spine continues, and $\mathrm{stop}$
otherwise. The nodes of group $c$ at depth $d+1$ are the two children of each
internal node of group $c$ at depth $d$ and, if $o=c$, the root of the new
pendant, and the other $b_d(c)-x(c)$ nodes of group $c$ at depth $d$ are leaves.
So, by \eqref{eq:groupstep}, this extension leads to
$(\sigma_{d+1},f_{d+1},b_{d+1})$. By Property~1 of Lemma~\ref{lem:levels2}, the
cost of the level at depth $d$ is
$\tail_p(n-E(\sigma_{d+1},f_{d+1}))=\tail_p(g_{d+1}(T))$. Therefore, by the
recurrence~\eqref{eq:dp2}, we get that, for $0\le d\le H$,
\begin{align*}
 \mathrm{OPT}'(\sigma_d,f_d,b_d)&\le\tail_p\bigl(g_{d+1}(T)\bigr)
 \\&\quad+\mathrm{OPT}'(\sigma_{d+1},f_{d+1},b_{d+1}).
\end{align*}
Starting from $\mathrm{OPT}'(\sigma_{H+1},f_{H+1},b_{H+1})=0$
and going up to $d=0$, we obtain that
\begin{align*}
    \mathrm{OPT}'(1,\mathbf 0,\mathbf 0)\le\sum_{d=0}^{H}\tail_p(g_{d+1}(T))=L_k(p).
\end{align*}

We now show that $L_k(p)\le\mathrm{OPT}'(1,\mathbf 0,\mathbf 0)$. Since $L_k(p)$
is the least average length of a $k$-feasible tree for $p$, it suffices
to show that $\mathrm{OPT}'(1,\mathbf 0,\mathbf 0)$ is the average length of some
$k$-feasible prefix tree. As for the first algorithm, this is not immediate,
because we compute $\mathrm{OPT}'$ through the recurrence, so we must check that
the choices made by \eqref{eq:dp2} build a valid tree. By the inequality just
proved, $\mathrm{OPT}'(1,\mathbf 0,\mathbf 0)\le L_k(p)$ is finite. Starting from
$(1,\mathbf 0,\mathbf 0)$, we move each time to a successor that attains the
minimum in \eqref{eq:dp2}. Each state reached has a finite value, so if it is not
terminal, it has a successor, since otherwise its value would be $+\infty$.
Moreover, the recurrence never returns to a state already met, so this process
stops at a terminal state, which has $n$ leaves. We thus
obtain states $(1,\mathbf 0,\mathbf 0)=\xi_0,\xi_1,\ldots,\xi_L=(\sigma_L,f_L,b_L)$, where $\xi_L$
is terminal with $E(\sigma_L,f_L)=n$, and, by \eqref{eq:dp2},
$\mathrm{OPT}'(1,\mathbf 0,\mathbf 0)=\sum_{d<L}\tail_p(n-E(\sigma_{d+1}, f_{d+1}))$.

We build a tree whose levels are described by $\xi_0,\ldots,\xi_L$, labeling
each node either as a spine node or with a group. We start with a root on the
spine. At each depth $d<L$, we apply the extension that leads from $\xi_d$ to
$\xi_{d+1}$. For every group $c$, $x(c)$ of the nodes labeled $c$, chosen
arbitrarily, get two children labeled $c$, and the others become leaves. If the
option is a group $j$, the spine node gets a spine child and a child labeled
$j$, and if the option is $\mathrm{stop}$, the spine node, if any, becomes a
leaf. By \eqref{eq:groupstep}, the new level is described by $\xi_{d+1}$, and the
construction stops at depth $L$ because $\xi_L$ is terminal. The spine nodes form
a path from the root to a leaf. Every other node descends from a child labeled
$j$ of a spine node and carries the same label $j$, so each pendant of this path
lies in a single group. At depth $L$ all the leaves have been placed, so the
tree has $n$ leaves, and, writing $\xi_L=(0,f_L,\mathbf 0)$, group $c$
has $f_L(c)\le k$ leaves by \eqref{eq:budget}. Hence each pendant of this path
lies in a group with at most $k$ leaves, so it has at most $k$ leaves. Therefore
the path is a spine, and the tree is $k$-feasible by Lemma~\ref{lem:path}. By
Property~1 of Lemma~\ref{lem:levels2}, the level at depth $d$ costs
$\tail_p(n-E(\sigma_{d+1},f_{d+1}))$. Therefore, by Lemma~\ref{lem:cost}, assigning the
symbols to its leaves in order of nondecreasing depth we obtain a tree of
average length $\mathrm{OPT}'(1,\mathbf 0,\mathbf 0)$. Hence, by the definition
of $L_k$ in~\eqref{eq:Lk}, we get that $L_k(p)\le\mathrm{OPT}'(1,\mathbf
0,\mathbf 0)$. Together with the first inequality, this gives
$\mathrm{OPT}'(1,\mathbf 0,\mathbf 0)=L_k(p)$. Thus, the tree built from
the successors that attain the minimum is optimal.
\end{proof}

It remains to compute $\mathrm{OPT}'(1,\mathbf 0,\mathbf 0)$ efficiently. The algorithm \Groups{}, whose pseudocode is given in
Algorithm~\ref{alg:groups}, evaluates the recurrence~\eqref{eq:dp2} by a dynamic programming approach, as Algorithm~\ref{alg:sizes} does for~\eqref{eq:dp1}. Unlike \Sizes{}, the successors are generated directly, by trying all the
extensions $(x,o)$, since a state has few extensions when $r$ is small. Since a
state consists of $2r+1$ integers in $\{0,\ldots,k\}$, the tables
$\mathit{Tab}'$ and $\mathit{Next}'$ are implemented as arrays indexed by the
states, where a state $(\sigma,f,b)$ corresponds to the integer whose digits in
base $k+1$ are $\sigma,f(1),\ldots,f(r),b(1),\ldots,b(r)$. For each state, the
algorithm also records an extension that attains the minimum, so that an optimal
tree can be rebuilt at the end of the execution.

\begin{algorithm}
\small
\caption{The algorithm \Groups}\label{alg:groups}
\begin{algorithmic}[1]
\Procedure{Groups}{$p_1,\ldots,p_n$, $k$}
 \State $q\gets\lceil n/k\rceil$, $r\gets2q-1$
 \State $\tail(0)\gets0$
 \For{$j=1,\ldots,n$} \State $\tail(j)\gets\tail(j-1)+p_{n-j+1}$ \EndFor
 \State $\mathit{Tab}',\mathit{Next}'\gets$ empty tables
 \State \Return $\Call{Opt$'$}{1,\mathbf 0,\mathbf 0}$
\EndProcedure
\Statex
\Function{Opt$'$}{$\sigma,f,b$}
 \If{$\mathit{Tab}'[\sigma,f,b]$ is defined}
  \State \Return $\mathit{Tab}'[\sigma,f,b]$
 \EndIf
 \If{$\sigma=0$ and $b=\mathbf 0$}
  \If{$E(\sigma,f)=n$} \State $v\gets0$ \Else \State $v\gets+\infty$ \EndIf
 \Else
  \State $v\gets+\infty$
  \State $O\gets\{\mathrm{stop}\}$
  \If{$\sigma=1$} \State $O\gets O\cup\{1,\ldots,r\}$ \EndIf
  \ForAll{$x$ with $0\le x(c)\le b(c)$ for every $c$}\label{ln:loopX}
   \ForAll{$o\in O$}
    \State compute $(\sigma',f',b')$ by \eqref{eq:groupstep}
    \If{$(\sigma',f',b')$ satisfies \eqref{eq:budget}}
     \State $\mathit{val}\gets\tail\bigl(n-E(\sigma',f')\bigr)$
     \State $\mathit{val}\gets\mathit{val}+\Call{Opt$'$}{\sigma',f',b'}$
     \If{$\mathit{val}<v$}
      \State $v\gets\mathit{val}$
      \State $\mathit{Next}'[\sigma,f,b]\gets(x,o)$
     \EndIf
    \EndIf
   \EndFor
  \EndFor
 \EndIf
 \State $\mathit{Tab}'[\sigma,f,b]\gets v$
 \State \Return $v$
\EndFunction
\end{algorithmic}
\end{algorithm}

Since every state is evaluated only once, the running time of Algorithm~\ref{alg:groups} depends on the number of states,
which is bounded by the next lemma.

\begin{lemma}\label{lem:nstates2}
The number of states of \Groups{} (Algorithm~\ref{alg:groups}) is at most $2(k+1)^{2r}$.
\end{lemma}
\begin{proof}
A state is determined by the bit $\sigma$ and by the $2r$ integers
$f(c),b(c)\in\{0,\ldots,k\}$, for $1\le c\le r$. Thus, there are at most $2(k+1)^{2r}$ states.
\end{proof}

The next theorem summarizes the correctness and the running time of
\Groups{} (Algorithm~\ref{alg:groups}).

\begin{theorem}\label{thm:groups}
Let $p$ be a probability distribution over the set
$S=\{s_1,\ldots,s_n\}$, with $p_1\ge\cdots\ge p_n$, and let $k$
be an integer with $1\le k\le n$. Then \Groups{} computes
$L_k(p)$, and an optimal $k$-feasible tree for $p$ can be constructed,
in time $2^{O(\lceil n/k\rceil\log(k+1))}$. In particular, for every constant
$\alpha>0$, the time is polynomial in $n$ whenever $k\ge\alpha n$.
\end{theorem}
\begin{proof}
We first prove that the algorithm is correct, that is, that it computes
$L_k(p)$. The function \textsc{Opt$'$} of Algorithm~\ref{alg:groups} computes
the right-hand side of \eqref{eq:dp2}, since it tries every extension $(x,o)$
and keeps exactly the triples that satisfy \eqref{eq:budget}, which are the
successors of the current state. Moreover, as observed above, the recursion
terminates and every state is evaluated once. Hence, the call on
$(1,\mathbf 0,\mathbf 0)$ returns $\mathrm{OPT}'(1,\mathbf 0,\mathbf 0)$, which
is $L_k(p)$ by Lemma~\ref{thm:groupscorrect}.

We now bound the running time. The running time of the algorithm is given by the
number of states times the time needed to evaluate a single state. By
Lemma~\ref{lem:nstates2}, there are at most $2(k+1)^{2r}$ states. We show that
each state can be evaluated in $O(r^2(k+1)^r)$ time.

Let $(\sigma,f,b)$ be a state that is not terminal. We first recall the cost of
the basic operations. A state consists of $2r+1$ integers, so computing the
triple $(\sigma',f',b')$ by \eqref{eq:groupstep}, testing \eqref{eq:budget},
computing $E(\sigma',f')$ by \eqref{eq:emitted}, computing the index of a state
in $\mathit{Tab}'$ and $\mathit{Next}'$, and recording an extension in
$\mathit{Next}'$ take $O(r)$ time each. The loop at line~\ref{ln:loopX} ranges
over the vectors $x$ with $0\le x(c)\le b(c)$ for $1\le c\le r$, which are
$\prod_{c=1}^r(b(c)+1)\le(k+1)^r$, since $b(c)\le k$ by \eqref{eq:budget}. For
each vector $x$, the inner loop ranges over at most $r+1$ options, and each of
its iterations takes $O(r)$ time. Hence evaluating $(\sigma,f,b)$ takes
$O((k+1)^r\cdot(r+1)\cdot r)=O(r^2(k+1)^r)$ time. A terminal state is evaluated
in $O(r)$ time.

Multiplying by the number of states, evaluating all the states takes
\begin{equation}\label{eq:rectime2}
 2(k+1)^{2r}\cdot O\bigl(r^2(k+1)^r\bigr)=O\bigl(r^2(k+1)^{3r}\bigr)
\end{equation}
time.

Besides evaluating the states, the algorithm also computes the values
$\tail(0),\ldots,\tail(n)$ in $O(n)$ time, and it builds an optimal tree by
following the recorded extensions from $(1,\mathbf 0,\mathbf 0)$, as in the
second part of the proof of Lemma~\ref{thm:groupscorrect}. By Property~4 of
Lemma~\ref{lem:cut}, the tree has at most $n$ levels, so this visits at most
$n+1$ states. For each of them, the algorithm keeps a list of the nodes of each
group on the current level, and applies the recorded extension in $O(r)$ time
plus constant time per node. Since the tree has $2n-1$ nodes, building it takes
$O(nr)$ time, and labeling its leaves as in Lemma~\ref{lem:cost} takes $O(n)$
more time. All these terms are $O(nr)$. Recall that $q=\lceil n/k\rceil$ and $r=2q-1$, so that $q\le r$ and $qk\ge n$.
Hence, Bernoulli's inequality gives $(k+1)^r\ge1+rk\ge qk\ge n$. Consequently,
$nr\le r(k+1)^r$, which implies that the term $O(nr)$ is dominated
by~\eqref{eq:rectime2}. Hence, the total running time of the algorithm is
$O(r^2(k+1)^{3r})$.

Finally, we express this bound in terms of $n$ and $k$. Since $r=2q-1<2q$ and
$\log(k+1)\ge1$, we have that $r^2=2^{2\log r}\le2^{2r}\le2^{4q\log(k+1)}$ and
$(k+1)^{3r}=2^{3r\log(k+1)}\le2^{6q\log(k+1)}$. Hence
\begin{equation*}
 r^2(k+1)^{3r}=2^{O(q\log(k+1))}=2^{O(\lceil n/k\rceil\log(k+1))}.
\end{equation*}
In particular, if $k\ge\alpha n$ for a constant $\alpha>0$, then
$q=\lceil n/k\rceil\le\lceil1/\alpha\rceil$ is a constant, so $r$ is a constant
as well, and $r^2(k+1)^{3r}\le r^2(n+1)^{3r}$ is a polynomial in $n$.
\end{proof}
\subsection{Combining the two algorithms}\label{sec:combine}

We can now prove Theorem~\ref{thm:main}. The running time of \Sizes{} (Algorithm~\ref{alg:sizes})
is small when $k$ is small, and that of \Groups{} (Algorithm~\ref{alg:groups}) is small when $k$
is large. It therefore suffices to run, for the given $n$ and $k$, the algorithm
with the smaller bound.

\begin{proof}[Proof of Theorem~\ref{thm:main}]
Let $e_1=\min\{k,\sqrt n\}$ and $e_2=\lceil n/k\rceil\log(k+1)$, so that
$\tau=\min\{e_1,e_2\}$. We run the algorithm whose bound has the smaller
exponent. If $e_1\le e_2$, we run Algorithm~\ref{alg:sizes}, which by
Theorem~\ref{thm:sizes} takes time $n2^{O(\min\{k,\sqrt n\})}=n2^{O(e_1)}
=n\,2^{O(\tau)}$. Otherwise, we run Algorithm~\ref{alg:groups}, which by
Theorem~\ref{thm:groups} takes time $2^{O(\lceil n/k\rceil\log(k+1))}=2^{O(e_2)}
=2^{O(\tau)}\le n2^{O(\tau)}$. In both cases, the time is $n\,2^{O(\tau)}$,
which proves \eqref{eq:main}.
\end{proof}

We conclude with two remarks. First, for $k\ge\lfloor n/2\rfloor$ no algorithm
of this section is needed. Indeed, every tree is then $k$-feasible, since
the smaller child of every internal node has at most half of its leaves, hence
at most $\lfloor n/2\rfloor\le k$ leaves. Therefore, a Huffman tree~\cite{huffman} is an
optimal $k$-feasible tree. Second, both
algorithms use only additions and comparisons of probabilities and costs. Therefore, if the probabilities are rational numbers with a common
denominator $\omega$, we may multiply all of them by $\omega$,
which does not change the optimal trees. Since every tree considered has height
at most $n-1$ by Property~4 of Lemma~\ref{lem:cut}, every cost computed by the
algorithms is an integer at most $(n-1)\omega$, hence with $O(\log n+\log\omega)$
bits. So each operation
takes time polynomial in the input length, and the running times above hold also
in exact arithmetic, up to this factor.

\section{\Block{}: A Linear time approximation algorithm}\label{sec:block}
In this section, we present a linear-time algorithm, which we call \Block{}, that constructs a
$k$-feasible tree whose average length is at most one bit away from the
optimum. Unlike the exact algorithms of Section~\ref{sec:exact}, which optimize over
the shapes of the $k$-feasible trees,  the approximation algorithm \Block{} directly splits the elements
$s_1,\ldots,s_n$, in nonincreasing order of their probabilities, into blocks of
$k$ consecutive elements, and then builds an optimal tree inside each block. We show that the resulting $k$-feasible tree is within one bit of the
optimum. 

Throughout this section, let $q=\lceil n/k\rceil$. We now describe the algorithm in detail. Formally, the blocks of consecutive elements and their corresponding probabilities are
\begin{align}\label{eq:blocks}
 I_j&=\bigl\{s_i:(j-1)k<i\le\min\{jk,n\}\bigr\},\nonumber\\
 Q_j&=\sum_{s_i\in I_j}p_i\quad \text{ for } 1\le j\le q.
\end{align}
Each block $I_j$ contains $k$ elements, except possibly the last one, which may be
smaller. The algorithm \Block{}, whose pseudocode is shown in
Algorithm~\ref{alg:block}, builds a $k$-feasible tree $T_{\rm bl}$ for $S$
as follows. For every block $I_j$, it builds a Huffman tree $H_j$ for the
probabilities of the elements of $I_j$, that is, a tree on $I_j$ of
weighted length $\Huff(I_j)$, with $\Huff$ as in \eqref{eq:FkA}. Then, if
$q\ge2$, it connects these trees by a path of $q-1$ tests, starting from the
root. For $j=1,\ldots,q-1$, the node of the path at depth $j-1$ tests whether
the unknown element lies in $I_j$. Then, its left child is the root of $H_j$, which
handles a positive answer, and its right child is the next node of the path, or
the root of $H_q$ if $j=q-1$. In this way, the blocks are tested one after the
other, and once the block of the unknown element is found, the search continues
inside the block with its Huffman tree.

\begin{algorithm}[!htbp]
\caption{The algorithm \textsc{Block}}\label{alg:block}
    \small
\begin{algorithmic}[1]
\Procedure{Block}{$p_1,\ldots,p_n$, $k$}
 \State $q\gets\lceil n/k\rceil$
 \For{$j=1,\ldots,q$}
  \State $H_j\gets$ a Huffman tree for the probabilities of the symbols of $I_j$
 \EndFor
 \State $T\gets H_q$
 \For{$j=q-1$ \textbf{down to} $1$}
  \State $v\gets$ a new node that tests whether the unknown symbol lies in $I_j$
  \State make the root of $H_j$ the left child of $v$, and the root of $T$ its right child
  \State $T\gets$ the tree rooted at $v$
 \EndFor
 \State \Return $T$
\EndProcedure
\end{algorithmic}
\end{algorithm}
By construction, the root of the subtree $H_j$ of $T_{\rm bl}$ lies at depth
\begin{equation}\label{eq:g}
 c_j=\min\{j,q-1\}\qquad\text{for }1\le j\le q.
\end{equation}
Moreover, one can see that the tree
$T_{\rm bl}$ constructed is $k$-feasible. Indeed, every test of the path has a child that is
the root of some $H_j$, which has at most $k$ leaves, and every internal node of
some $H_j$ has two children with at most $k$ leaves. In addition, since the leaf of $s_i$ of $I_j$ lies at depth $c_j+\ell_{H_j}(s_i)$, where $\ell_{H_j}(s_i)$ is the depth of the  leaf of $s_i$ in $H_j$, we have that the average length $\mathbb{E}[T_{\rm bl}]$ of $T_{\rm bl}$ satisfies
\begin{align}\label{eq:blockcost}
  \mathbb{E}[T_{\rm bl}]&=\sum_{j=1}^q\sum_{s_i\in I_j}p_i\bigl(c_j+\ell_{H_j}(s_i)\bigr)\nonumber\\
 &=\sum_{j=1}^qQ_jc_j+\sum_{j=1}^q\Huff(I_j),
\end{align}
where the second equality holds because $Q_j=\sum_{s_i\in I_j}p_i$ and
$\sum_{s_i\in I_j}p_i\ell_{H_j}(s_i)=\Huff(I_j)$.

We now show that the $k$-feasible tree $T_{\rm bl}$  constructed by \Block{} is at most one bit
away from the optimum. The idea is to compare $T_{\rm bl}$ with an optimal
$k$-feasible tree $T$ block by block, showing that, on average, the
element of each block are at most one level deeper in $T_{\rm bl}$ than in $T$, as shown in the theorem below.

\begin{theorem}\label{th:block}
Let $p$ be a probability distribution over the set
$S=\{s_1,\ldots,s_n\}$, with $p_1\ge\cdots\ge p_n$, and let $k$
be an integer with $1\le k\le n$. Then \Block{} constructs a $k$-feasible
tree $T_{\rm bl}$ in $O(n)$ time, and its average length satisfies
\begin{equation}\label{eq:onebit}
 L_k(p)\le\mathbb{E}[T_{\rm bl}]\le L_k(p)+1-Q_q\le L_k(p)+1,
\end{equation}
where $q=\lceil n/k\rceil$ is the number of blocks and
$Q_q=\sum_{s_i\in I_q}p_i$ is the probability of the last block $I_q$.
\end{theorem}
\begin{proof}
We first bound the running time. Then we prove~\eqref{eq:onebit}, by comparing
$T_{\rm bl}$ with an optimal $k$-feasible tree block by block.

Since $p_1\ge\cdots\ge p_n$, the elements of each block are given in order of
nonincreasing probability. A Huffman tree on $a$ weights given in sorted order
can be built in $O(a)$ time~\cite{vanleeuwen}. Therefore, since the blocks
contain $n$ elements in total, all the trees $H_j$ can be built in $O(n)$ time.
Moreover, the path connecting these trees is built in $O(q)=O(n)$ time, since
$q\le n$. Thus, the whole algorithm runs in $O(n)$ time.

We now prove~\eqref{eq:onebit}. The leftmost inequality is immediate, since
$T_{\rm bl}$ is a $k$-feasible tree. For the other ones, let $T$ be an
optimal $k$-feasible tree for $p$, and let $\ell_i=\ell_T(s_i)$ be the
depth of the leaf of $s_i$ in $T$. By Lemma~\ref{lem:cost}, we may assume that
$\ell_1\le\cdots\le\ell_n$, so that $\sum_{i=1}^np_i\ell_i=L_k(p)$.

Now, fix a block $I_j$. In $T$, the elements of $I_j$ may be scattered in
different subtrees. However, we can show that they can be gathered into a single tree on $I_j$, as if it were rooted at depth $j-1$ of $T$, without
increasing their depths. In other words, there is a tree on $I_j$ in
which each $s_i$ has depth at most $\ell_i-(j-1)$. Indeed, since the elements of
$I_j$ have indices larger than $(j-1)k$, and $0\le j-1<q$, by
Lemma~\ref{lem:tail} with $t=j-1$ we obtain that
\begin{equation*}
 \sum_{s_i\in I_j}2^{-(\ell_i-(j-1))}=2^{\,j-1}\sum_{s_i\in I_j}2^{-\ell_i}\le1 .
\end{equation*}
In particular, each term is at most one, so that $\ell_i-(j-1)\ge0$. Hence, by
Lemma~\ref{lem:kraft}, a tree $T_j$ on $I_j$ with these depths exists. Now, in
$T_{\rm bl}$ the subtree of the elements of $I_j$ lie below the root of $H_j$, at depth $c_j$.
If we placed the tree $T_j$ just found below this root, each $s_i$ would have depth at
most $c_j+\ell_i-(j-1)$ in $T_{\rm bl}$. By~\eqref{eq:g}, we have
$c_j-(j-1)=1$ if $j<q$ and $c_q-(q-1)=0$, so this depth is at most $\ell_i+1$ if
$j<q$, and at most $\ell_i$ if $j=q$. The Huffman tree $H_j$ does at least as
well, since $\Huff(I_j)$ is the least weighted length of a tree on $I_j$.
Hence, it follows that
\begin{equation}\label{eq:huffblock}
 Q_jc_j+\Huff(I_j)\le\sum_{s_i\in I_j}p_i\bigl(\ell_i+\varepsilon_j\bigr),
\end{equation}
where $\varepsilon_j=1$ if $j<q$ and $\varepsilon_q=0$. In other words, the elements
of a block other than the last one cost, on average, at most one more level
than in $T$, and those of the last block cost no more than in $T$.

Finally, summing~\eqref{eq:huffblock} over the blocks and
using~\eqref{eq:blockcost}, we get that
\begin{align*}
 \mathbb{E}[T_{\rm bl}]&=\sum_{j=1}^q\bigl(Q_jc_j+\Huff(I_j)\bigr)\\
 &\le\sum_{i=1}^np_i\ell_i+\sum_{j=1}^{q-1}Q_j\\&=L_k(p)+1-Q_q\le L_k(p)+1,
\end{align*}
where the second equality follows from $\sum_ip_i\ell_i=L_k(p)$ and
$\sum_{j=1}^qQ_j=1$, and the last inequality from $Q_q\ge0$.
\end{proof}

The guarantee of Theorem~\ref{th:block} cannot be improved in general, as the
next proposition shows.

\begin{proposition}\label{prop:sharpblock}
For every $k\ge2$ and $n>k$, the supremum of $\mathbb{E}[T_{\rm bl}]-L_k(p)$
over the probability distributions $p$ over $S$ with positive probabilities and
$p_1\ge\cdots\ge p_n$ is one.
\end{proposition}
\begin{proof}
By Theorem~\ref{th:block}, the supremum is at most one. For the converse, the
idea is to concentrate almost all the probability on $s_1$. An optimal tree can
then separate $s_1$ with the first test, while \Block{} places $s_1$ inside the
first block, below an extra test, so it pays almost one more test.

Let $0<t<1/n$, and let $p_1=1-t$ and $p_i=t/(n-1)$ for $2\le i\le n$. Then
$p_1>p_2=\cdots=p_n>0$. Since $n>k$, we have $q\ge2$, so the root of $H_1$ lies
at depth $c_1=1$ in $T_{\rm bl}$. Moreover, $H_1$ has $k\ge2$ leaves, so the leaf
of $s_1$ lies at depth at least two, and $\mathbb{E}[T_{\rm bl}]\ge2(1-t)$. On
the other hand, consider the tree that corresponds to a linear search,
which asks whether the unknown symbol is $s_1$, then whether it is $s_2$, and so
on. This tree is $k$-feasible, since every internal node has a leaf child, and  the symbol $s_1$
has depth one and every other symbol has depth at most $n-1$. Hence, we have that
$L_k(p)\le(1-t)+t(n-1)=1+t(n-2)$. Consequently, we obtain that
\begin{equation*}
 \mathbb{E}[T_{\rm bl}]-L_k(p)\ge2(1-t)-1-t(n-2)=1-tn,
\end{equation*}
which tends to one as $t$ tends to zero.
\end{proof}

We conclude with a remark on a variant of \Block{}. Instead of blocks of $k$ consecutive
elements, one may split the sorted elements into consecutive intervals of at most
$k$ elements each, test the intervals one after the other, and build a Huffman
tree inside each of them. The best such partition can be computed by a dynamic
program over the suffixes of the sorted sequence, in $O(nk^2)$ time. Since the
blocks of \Block{} form one such partition, the resulting tree is never worse
than $T_{\rm bl}$, so it also satisfies \eqref{eq:onebit}. Moreover, on the distributions
used in the proof of Proposition~\ref{prop:sharpblock}, its average length tends
to $L_k(p)$ as $t$ tends to zero, since it can put $s_1$ alone in the first
interval. However,  we do not know whether its worst-case guarantee is better than one
bit.

\section{Entropy bounds on $L_k(p)$}\label{sec:entropy}
For binary trees without restrictions on the test size, it is well known that the
average length of an optimal tree for $p$ lies between $H(p)$ and
$H(p)+1$~\cite{shannon1948}. With the additional constraint on the test size,
the upper bound no longer holds, since a test can exclude at most $k$ elements at
a time, while the lower bound $H(p)$ still holds. In this section, we
show that the average length $L_k(p)$ of an optimal $k$-feasible tree can still be bounded, up to a factor two and two bits, by  the Shannon entropy $H(p)$ together with the mean
rank
\begin{equation}\label{eq:meanrank}
 R(p)=\sum_{i=1}^np_i\,(i-1),
\end{equation}
which is the expected number of elements that precede an unknown elements in the
sorted list $s_1,\ldots,s_n$. Equivalently, $R(p)+1$ is also the expected number of
guesses needed to find the unknown element when the elements are guessed one at a
time, in the order $s_1,s_2,\ldots$, until the right one is found. This guessing problem has been studied by Massey~\cite{massey}. Using known bounds for this problem, we also derive bounds on
$L_k(p)$ in terms of the entropy alone.
Finally, we show that, taking into account the probabilities of the blocks constructed by the algorithm \Block{} (Algorithm~\ref{alg:block}), the factor two can be replaced by an additive constant.

We start by showing, in the following lemma, an intermediate result that we
will need later. Specifically, we give a
lower bound on the depths of the leaves of a $k$-feasible tree.

\begin{lemma}\label{lem:fewshallow}
Let $T$ be a $k$-feasible tree for $S$, and let $\ell_1\le\cdots\le\ell_n$
be the depths of its leaves in nondecreasing order. Then
$\ell_i\ge\lceil(i-1)/k\rceil$ for every $1\le i\le n$.
\end{lemma}
\begin{proof}
We first show that, for every integer $d\ge0$, the tree $T$ has at most $dk+1$ leaves of
depth at most $d$, and then we deduce the bound on such depths.

Let $u_0,\ldots,u_D$ be a spine of $T$, which exists by Lemma~\ref{lem:path}.
Recall that, for $1\le r\le D$, the pendant at depth $r$ is the subtree rooted
at the child of $u_{r-1}$ off the spine. Since its root has depth $r$, all its
leaves have depth at least $r$. Moreover, every leaf of $T$ is either the last
spine node $u_D$ or a leaf of one of the pendants.

Fix $d\ge0$, and consider a leaf of depth at most $d$. Such a leaf is either $u_D$, if
$D\le d$, or a leaf of one of the pendants at depths $1,\ldots,d$, since a
pendant at depth $d+1$ or more has only leaves of depth at least $d+1$. Since there are at most $d$ such pendants, each with at most $k$ leaves, it follows that at most
$dk$ leaves of depth at most $d$ lie in pendants, and at most $dk+1$ when we
also count $u_D$.

We now deduce the bound on the depths. Fix $1\le i\le n$. If $i=1$, the bound
$\ell_1\ge0$ is trivial. Thus, we assume that $i>1$. From what we have proved before, for every
integer $d\ge0$, at most $dk+1$ leaves of $T$ have depth at most $d$. Moreover,
since the depths are in nondecreasing order, at least $i$ leaves of $T$ have
depth at most $\ell_i$, namely those of depths $\ell_1,\ldots,\ell_i$.
Therefore, taking $d=\ell_i$, we get $i\le\ell_ik+1$, that is,
$\ell_i\ge(i-1)/k$. Since $\ell_i$ is an integer, this implies
that $\ell_i\ge\lceil(i-1)/k\rceil$, which concludes the proof.
\end{proof}

We can now show that the average length $L_k(p)$ of an optimal $k$-feasible tree for $p$ is bounded from
below and from above in terms of $H(p)$ and $R(p)$.

\begin{theorem}\label{th:rankentropy}
Let $p$ be a probability distribution over the set
$S=\{s_1,\ldots,s_n\}$, with $p_1\ge\cdots\ge p_n$, and let $k$
be an integer with $1\le k\le n$. Then, it holds that
\begin{align}
 \max\Bigl\{H(p),\ \frac{R(p)}{k}\Bigr\}&\le L_k(p)\notag\\
 &\le H(p)+\frac{R(p)}{k}+2\label{eq:rankentropy}\\
 &\le2\max\Bigl\{H(p),\ \frac{R(p)}{k}\Bigr\}+2.\notag
\end{align}
\end{theorem}
\begin{proof}
We first prove the two lower bounds $L_k(p)\ge H(p)$ and $L_k(p)\ge R(p)/k$.
The bound $L_k(p)\ge H(p)$ is immediate. Indeed, since a $k$-feasible tree is also a tree, its average length is at 
least $H(p)$~\cite{shannon1948}.

We now prove that $L_k(p)\ge R(p)/k$. Let $T$ be an optimal $k$-feasible
tree for $p$, and let $\ell_1\le\cdots\le\ell_n$ be the depths of its leaves in
nondecreasing order. By Lemma~\ref{lem:cost}, we may assume that the more
probable symbols have the shallower leaves, that is, $\ell_T(s_i)=\ell_i$ for
every $i$. Then, we have that
\begin{align*}
 L_k(p)&=\sum_{i=1}^np_i\,\ell_i\\
 &\stackrel{(a)}{\ge}\sum_{i=1}^np_i\Bigl\lceil\frac{i-1}{k}\Bigr\rceil\\
 &\stackrel{(b)}{\ge}\frac1k\sum_{i=1}^np_i\,(i-1)\\
 &\stackrel{(c)}{=}\frac{R(p)}{k},
\end{align*}
where (a) follows from Lemma~\ref{lem:fewshallow}, (b) follows from
$\lceil x\rceil\ge x$, and (c) from the definition of $R(p)$ in~\eqref{eq:meanrank}.

We now prove the upper bound. Let $T_{\rm bl}$ be the $k$-feasible tree
for $p$ obtained from Algorithm~\ref{alg:block}. Since $T_{\rm bl}$ is
$k$-feasible, we have that $L_k(p)\le\mathbb{E}[T_{\rm bl}]$. Thus, we just need to
upper bound the average length $\mathbb{E}[T_{\rm bl}]$ of $T_{\rm bl}$. From
\eqref{eq:blockcost}, we recall that
\begin{equation}\label{eq:blockcost_}
 \mathbb{E}[T_{\rm bl}]=\sum_{j=1}^qQ_jc_j+\sum_{j=1}^q\Huff(I_j),
\end{equation}
where $q=\lceil n/k\rceil$, $I_1,\ldots,I_q$ are the
blocks and $Q_1,\ldots,Q_q$ their probabilities, defined in~\eqref{eq:blocks},
$c_j$ is the depth of the root of the Huffman tree $H_j$ of $I_j$ in
$T_{\rm bl}$, and $\Huff(I_j)$ is the weighted length of $H_j$, that is, the
least weighted length of a tree on $I_j$.
We now bound the two sums on the right-hand side of~\eqref{eq:blockcost_}
separately.

For the first sum, since the elements are split in order into blocks of $k$
consecutive elements, the element $s_i$ lies in the block $I_j$ with
$j=\lceil i/k\rceil$. Hence, we get that
\begin{align}
 \sum_{j=1}^qQ_jc_j
 &\stackrel{(a)}{=}\sum_{j=1}^q\sum_{s_i\in I_j}p_ic_j\nonumber\\
 &\stackrel{(b)}{\le}\sum_{i=1}^np_i\Bigl\lceil\frac ik\Bigr\rceil\nonumber\\
 &\stackrel{(c)}{\le}\sum_{i=1}^np_i\Bigl(1+\frac{i-1}{k}\Bigr)\nonumber\\
 &\stackrel{(d)}{=}1+\frac{R(p)}{k},\label{eq:bound_sum_1}
\end{align}
where (a) follows from $Q_j=\sum_{s_i\in I_j}p_i$, (b) follows from
$c_j\le j=\lceil i/k\rceil$ for $s_i\in I_j$, by \eqref{eq:g}, (c) follows from
$\lceil i/k\rceil=\lfloor(i-1)/k\rfloor+1\le1+(i-1)/k$, and (d) follows from
$\sum_ip_i=1$ and the definition of $R(p)$ in~\eqref{eq:meanrank}.

For the second sum, fix a block $I_j$. If $Q_j=0$, then $\Huff(I_j)=0$. If
$Q_j>0$, let $p^{(j)}$ be the probability distribution on $I_j$ defined by
$p^{(j)}(s_i)=p_i/Q_j$ for $s_i\in I_j$. Since multiplying all the weights by
the same positive number does not change which trees are optimal, the tree $H_j$ is also
a Huffman tree for $p^{(j)}$. We recall that a Huffman tree has average length at most the entropy plus
one~\cite{cover}, that is,
\begin{equation}\label{eq:huffman_bound}
 \sum_{s_i\in I_j}\frac{p_i}{Q_j}\,\ell_{H_j}(s_i)\le H\bigl(p^{(j)}\bigr)+1 .
\end{equation}
Since $\Huff(I_j)=\sum_{s_i\in I_j}p_i\,\ell_{H_j}(s_i)$ is $Q_j$ times the left-hand
side of~\eqref{eq:huffman_bound}, we get that
\begin{align}\label{eq:huffman_bound_single_block}
 \Huff(I_j)&\le Q_j\,H\bigl(p^{(j)}\bigr)+Q_j\nonumber\\
 &=\sum_{s_i\in I_j}p_i\log\frac{Q_j}{p_i}+Q_j\nonumber\\
 &=\sum_{s_i\in I_j}p_i\log\frac1{p_i}+Q_j\log Q_j+Q_j,
\end{align}
where terms with $p_i=0$ are zero. This bound also holds if $Q_j=0$, since then
all its terms are zero. Summing~\eqref{eq:huffman_bound_single_block} over the blocks, we obtain that
\begin{align}\label{eq:bound_sum_2}
 \sum_{j=1}^q\Huff(I_j)
 &\le\sum_{i=1}^np_i\log\frac1{p_i}+\sum_{j=1}^qQ_j\log Q_j+\sum_{j=1}^qQ_j\nonumber\\
 &\le H(p)+1,
\end{align}
since $\sum_ip_i\log(1/p_i)=H(p)$, $Q_j\log Q_j\le0$ for every $j$, and
$\sum_jQ_j=1$.

Substituting~\eqref{eq:bound_sum_1} and~\eqref{eq:bound_sum_2} into~\eqref{eq:blockcost_} yields
\begin{equation}
    \mathbb{E}[T_{\rm bl}]\le H(p)+R(p)/k+2.
\end{equation}
Since $L_k(p)\le\mathbb{E}[T_{\rm bl}]$, this proves the upper bound
in~\eqref{eq:rankentropy}. Finally, since
$H(p)+R(p)/k\le2\max\{H(p),R(p)/k\}$, we also obtain the last inequality, which
concludes the proof.
\end{proof}
Theorem~\ref{th:rankentropy} shows that $H(p)$ and $R(p)$
together determine $L_k(p)$ up to a factor two and two bits. Moreover, the upper bound of Thorem~\ref{th:rankentropy} is achieved by the $k$-feasible tree $T_{\rm bl}$, which can be built in
$O(n)$ time by Theorem~\ref{th:block}.

We now rewrite the bounds on $L_k(p)$ in terms of the entropy alone. To this end, we
use the well-known bounds on the expected number $R(p)+1$ of guesses needed to find the unknown element through a
sequential search, due to Massey~\cite{massey}, McEliece and Yu~\cite{mcelieceyu},
and De Santis, Gaggia, and Vaccaro~\cite{dsgv}. Specifically, we recall two
simple bounds on $R(p)$, written in our notation. For every probability
distribution $p$ over $S$ with $p_1\ge\cdots\ge p_n$ and $n\ge2$, we have that
\begin{equation}\label{eq:mcelieceyu}
 R(p)\le\frac{n-1}{2\log n}H(p)
\end{equation}
by~\cite{mcelieceyu}, and, if $H(p)\ge2$, that
\begin{equation}\label{eq:massey}
 R(p)\ge2^{H(p)-2}
\end{equation}
by~\cite{massey}. Combining these two bounds with Theorem~\ref{th:rankentropy},
we get the following corollary.

\begin{corollary}\label{cor:entropy}
Let $p$ be a probability distribution over the set
$S=\{s_1,\ldots,s_n\}$, with $p_1\ge\cdots\ge p_n$, and let $k$
be an integer with $1\le k\le n$. If $n\ge2$, then
\begin{equation}\label{eq:entropyupper}
 H(p)\le L_k(p)\le\Bigl(1+\frac{n-1}{2k\log n}\Bigr)H(p)+2 .
\end{equation}
Moreover, if $H(p)\ge2$, then
\begin{equation}\label{eq:entropylower}
 L_k(p)\ge\frac{2^{H(p)-2}}{k} .
\end{equation}
\end{corollary}
\begin{proof}
The lower bound $L_k(p)\ge H(p)$ in~\eqref{eq:entropyupper} is part of
Theorem~\ref{th:rankentropy}. For the upper bound, Theorem~\ref{th:rankentropy}
and~\eqref{eq:mcelieceyu} give
\begin{align*}
 L_k(p)&\le H(p)+\frac{R(p)}{k}+2\\&\le H(p)+\frac{n-1}{2k\log n}H(p)+2\\ &=\Bigl(1+\frac{n-1}{2k\log n}\Bigr)H(p)+2.
\end{align*}
Finally, if $H(p)\ge2$, Theorem~\ref{th:rankentropy} and~\eqref{eq:massey} give
$L_k(p)\ge R(p)/k\ge2^{H(p)-2}/k$, which proves~\eqref{eq:entropylower}.
\end{proof}

Both bounds of Corollary~\ref{cor:entropy} can be slightly improved by using the sharper, but implicit,
bounds in~\cite{dsgv}. In fact, for the upper bound, one can replace~\eqref{eq:mcelieceyu}
with the bound 
of~\cite[Theorem~3.4]{dsgv}, and for the lower bound, one can
similarly replace~\eqref{eq:massey} with the tight upper bound on the entropy
of~\cite[Theorem~4.3]{dsgv}.
However, these improvements do not change the order of the coefficient of $H(p)$
in~\eqref{eq:entropyupper}. Indeed, the coefficient of $H(p)$ in~\eqref{eq:entropyupper} cannot be improved
in general. Suppose that, for some numbers $c$ and $b$, every probability
distribution $p$ over $S$ satisfies $L_k(p)\le c\,H(p)+b$, and let $u$ be the
uniform distribution over $S$. Then $H(u)=\log n$ and
$R(u)=\frac1n\sum_{i=1}^n(i-1)=(n-1)/2$. Therefore, from Theorem~\ref{th:rankentropy} we get that
\begin{equation*}
 c\log n+b\ge L_k(u)\ge\frac{R(u)}{k}=\frac{n-1}{2k},
 \end{equation*}
which implies that
 \begin{equation}\label{eq:bound_on_c}
 c\ge\frac{n-1}{2k\log n}-\frac{b}{\log n}.
\end{equation}
The right-hand side of~\eqref{eq:bound_on_c} differs from the coefficient
$1+(n-1)/(2k\log n)$ of $H(p)$ in~\eqref{eq:entropyupper} by at most
$1+b/\log n$, which is at most a constant when $b$ does not depend on $n$. Moreover, when
$k$ is small compared with $n/\log n$, the quantity $(n-1)/(2k\log n)$ tends to
infinity, and therefore both the right-hand side of~\eqref{eq:bound_on_c} and the
coefficient in~\eqref{eq:entropyupper} tend to infinity, while their difference
stays bounded. Hence, the ratio between the two tends to one, and the
coefficient in~\eqref{eq:entropyupper} is the best possible up to lower-order
terms. 

We conclude the section by showing that, by taking into account the
probabilities of the blocks constructed by Algorithm~\ref{alg:block}, the factor
two in Theorem~\ref{th:rankentropy} can be replaced by an additive constant. We recall that $q=\lceil n/k\rceil$, and that
$I_1,\ldots,I_q$ and $Q_1,\ldots,Q_q$ are the blocks and their probabilities
defined in~\eqref{eq:blocks}. Moreover, we denote by $Q=(Q_1,\ldots,Q_q)$  the probability
distribution of the blocks, and by $H(Q)$ its Shannon entropy. Since every element of
$I_j$ is at least as probable as every element of $I_{j+1}$, and $I_j$ has at
least as many elements as $I_{j+1}$, we have that $Q_1\ge\cdots\ge Q_q$. Hence, applying the definition in~\eqref{eq:meanrank} to $Q$, the mean rank $Q$ is
\begin{equation}\label{eq:mean_rank_Q}
 R(Q)=\sum_{j=1}^qQ_j\,(j-1),
\end{equation}
which corresponds to the expected number of blocks that precede the block of the unknown element.

The next theorem shows that $H(p)$, together with $H(Q)$ and $R(Q)$, determines
$L_k(p)$ up to two bits.
\begin{theorem}\label{th:blockentropy}
Let $p$ be a probability distribution over the set
$S=\{s_1,\ldots,s_n\}$, with $p_1\ge\cdots\ge p_n$, and let $k$
be an integer with $1\le k\le n$. Then
\begin{align}\label{eq:blockentropy}
 \max\bigl\{H(p),\ H(p)-&H(Q)+R(Q)\bigr\}\le L_k(p)
 \nonumber\\&\le H(p)-H(Q)+R(Q)+2-Q_q.
\end{align}
In particular, the lower and upper bounds in~\eqref{eq:blockentropy} differ by
at most two.
\end{theorem}
\begin{proof}
We first prove the lower bounds.
The bound $L_k(p)\ge H(p)$ follows from Theorem~\ref{th:rankentropy}. Thus, let us prove that  $L_k(p)\geq H(p)-H(Q)+R(Q)$. Let $T$ be an optimal $k$-feasible tree for $p$, and
let $\ell_1\le\cdots\le\ell_n$ be the depths of its leaves in nondecreasing
order. By Lemma~\ref{lem:cost}, we may assume that $\ell_T(s_i)=\ell_i$ for
every $i$, so that $L_k(p)=\sum_ip_i\ell_i$. For $1\le j\le q$, let
$K_j=\sum_{s_i\in I_j}2^{-\ell_i}$ be the Kraft sum of the depths of the
leaves associated with the elements of $I_j$. Since the elements of $I_j$ have indices larger than
$(j-1)k$, and $0\le j-1<q$, Lemma~\ref{lem:tail} with $t=j-1$ gives
$K_j\le2^{-(j-1)}$. Hence, we get that
\begin{align*}
 L_k(p)-H(p)
 &\stackrel{(a)}{=}\sum_{i=1}^np_i\log\frac{p_i}{2^{-\ell_i}}\\
 &=\sum_{j=1}^q\ \sum_{s_i\in I_j}p_i\log\frac{p_i}{2^{-\ell_i}}\\
 &\stackrel{(b)}{\ge}\sum_{j=1}^qQ_j\log\frac{Q_j}{K_j}\\
 &=\sum_{j=1}^qQ_j\log Q_j+\sum_{j=1}^qQ_j\log\frac1{K_j}\\
 &\stackrel{(c)}{\ge}\sum_{j=1}^qQ_j\log Q_j+\sum_{j=1}^q(j-1)\,Q_j\\
 &\stackrel{(d)}{=}-H(Q)+R(Q),
\end{align*}
where terms with $p_i=0$ or $Q_j=0$ are zero, (a) follows from
$L_k(p)=\sum_ip_i\ell_i$ and $H(p)=\sum_ip_i\log(1/p_i)$, (b) follows from
the log-sum inequality~\cite{cover}, which states that
$\sum_ia_i\log(a_i/b_i)\ge a\log(a/b)$ for nonnegative numbers $a_i$ and $b_i$
with $a=\sum_ia_i$ and $b=\sum_ib_i$. We apply it to each block $I_j$, with $a_i=p_i$ and $b_i=2^{-\ell_i}$ for $s_i\in I_j$, so that $a=Q_j$ and $b=K_j$. Finally, (c) follows
from $K_j\le2^{-(j-1)}$, and (d) from the definitions of $H(Q)$ and
$R(Q)$.

We now prove the upper bound. Let $T_{\rm bl}$ be the $k$-feasible tree
obtained from Algorithm~\ref{alg:block}. Since $T_{\rm bl}$ is
$k$-feasible, we have that $L_k(p)\le\mathbb{E}[T_{\rm bl}]$. Thus, we just need to
upper bound the average length $\mathbb{E}[T_{\rm bl}]$ of $T_{\rm bl}$. From
\eqref{eq:blockcost}, we recall that
\begin{equation}\label{eq:blockcost_2}
 \mathbb{E}[T_{\rm bl}]=\sum_{j=1}^qQ_jc_j+\sum_{j=1}^q\Huff(I_j).
\end{equation} 
We now bound the two sums on the right-hand side of~\eqref{eq:blockcost_2}.
By~\eqref{eq:g}, since $c_j=j$ for $j<q$ and $c_q=q-1$, we can write the first sum as
\begin{equation}\label{eq:first_sum_2}
 \sum_{j=1}^qQ_jc_j=\sum_{j=1}^q(j-1)\,Q_j+\sum_{j=1}^{q-1}Q_j=R(Q)+1-Q_q,
\end{equation}
where the last equality holds since $\sum_jQ_j=1$. For the second sum, the
leftmost inequality in~\eqref{eq:bound_sum_2}, from the proof of
Theorem~\ref{th:rankentropy}, gives
\begin{align}\label{eq:second_sum_2}
 \sum_{j=1}^q\Huff(I_j)&\le \sum_{i=1}^n p_i\log \frac{1}{p_i}+\sum_{j=1}^q Q_j\log Q_j + \sum_{j=1}^q Q_j\nonumber\\ 
 &= H(p)-H(Q)+1,
\end{align}
where the equality follows from $\sum_ip_i\log(1/p_i)=H(p)$,
$\sum_jQ_j\log Q_j=-H(Q)$ and $\sum_jQ_j=1$. 
Substituting~\eqref{eq:first_sum_2}
and~\eqref{eq:second_sum_2} into~\eqref{eq:blockcost}, and since
$L_k(p)\le\mathbb{E}[T_{\rm bl}]$, we get that
\begin{equation}
    L_k(p)\le H(p)-H(Q)+R(Q)+2-Q_q.
\end{equation}
Finally, the difference between the upper bound and the lower bound
$H(p)-H(Q)+R(Q)$ is $2-Q_q\le2$, which concludes the proof.
\end{proof}

Interestingly, the bound of Theorem~\ref{th:blockentropy} can be equivalently written in terms of the
Kullback--Leibler divergence~\cite{cover}. Let $\pi=(\pi_1,\ldots,\pi_q)$ with
$\pi_j=2^{-c_j}$, which is a probability distribution, since
$\sum_j\pi_j=\sum_{j<q}2^{-j}+2^{-(q-1)}=1$ by~\eqref{eq:g}. The Kullback--Leibler divergence of
$Q$ from $\pi$ is
\begin{align*}
 D(Q\|\pi)&=\sum_{j=1}^qQ_j\log\frac{Q_j}{\pi_j}\\
 &=\sum_{j=1}^qQ_j\log Q_j+\sum_{j=1}^qQ_jc_j\\
 &=R(Q)+1-Q_q-H(Q),
\end{align*}
where terms with $Q_j=0$ are zero, the second equality follows from
$\log(1/\pi_j)=c_j$, and the last one follows from~\eqref{eq:first_sum_2} and
the definition of $H(Q)$. Hence, the bounds in~\eqref{eq:blockentropy} can be rewritten as
\begin{equation*}
 H(p)+D(Q\|\pi)-1+Q_q\le L_k(p)
 \le H(p)+D(Q\|\pi)+1.
\end{equation*}
Thus, the average length $L_k(p)$ of an optimal $k$-feasible prefix tree is
within one bit of $H(p)+D(Q\|\pi)$. In particular, $L_k(p)$ exceeds $H(p)$
by more than a constant if and only if $D(Q\|\pi)$ is large, that is, if and
only if the probabilities of the blocks are far from $\pi_j=2^{-c_j}$.

\section{Conclusions and Open Problems}

We studied the minimum expected number of membership queries when
each query contains at most $k$ elements. The spine characterization
of feasible trees yields exact dynamic programming algorithms that
run in subexponential time for every $k$, in polynomial time when
$k=O(\log n)$ or $k=\Omega(n)$, and in linear time for fixed $k$,
assuming sorted probabilities. We also gave a linear-time block
construction whose expected cost exceeds $L_k(p)$ by at most one
query. Finally, our entropy bounds quantify the roles of source
uncertainty and mean rank in the value $L_k(p)$. More precisely, the bounds involving
the block distribution locate $L_k(p)$ within one bit of
$H(p)+D(Q\|\pi)$, identifying the divergence term as the additional
cost imposed by the query-size constraint, up to an additive constant.

Several questions remain open. The central algorithmic problem is
whether an optimal search strategy can be computed in polynomial time for
arbitrary $n$ and $k$, or whether a hardness result can be established.
For approximation, the one-bit guarantee is sharp for
\textsc{Block}, but this does not exclude better guarantees for other
algorithms. In particular, does optimizing the partition into
consecutive intervals of at most $k$ elements yield a universal
additive error strictly smaller than one? More generally, can an
additive error of $\varepsilon$ be achieved in polynomial time for
every fixed $\varepsilon>0$?
A further direction is to determine sharp upper and lower bounds on
$L_k(p)$ for fixed $n$, $k$, and $H(p)$, together with the distributions
attaining them.

\appendices
\section{Proof of Lemma~\ref{lem:cost}}\label{app:lem:cost}
\begin{proof}

We first show that the sorted labeling is optimal, and then we compute its
average length. Let $T'$ be a tree with the same shape as $T$, and
suppose that $p_i\ge p_j$ but the leaf of $s_i$ is deeper than the leaf of
$s_j$. Exchanging the labels $s_i$ and $s_j$ changes the average length by
$-(p_i-p_j)\bigl(\ell_{T'}(s_i)-\ell_{T'}(s_j)\bigr)\le0$. Repeating such
exchanges turns $T'$ into the sorted labeling without increasing the average
length.

Now, consider the tree where the elements $s_1,\ldots,s_n$ are mapped to
the leaves in order of nondecreasing depth. Here, an element $s_i$ at depth $\ell$ contributes
$p_i\,\ell=\sum_{d=0}^{\ell-1}p_i$ to the average length, that is, $p_i$ once
for every level $d$ above its leaf. Thus, the contribution of level $d$ is the total
probability of the elements at depth at least $d+1$. These elements occupy the
$g_{d+1}(T)$ deepest leaves, which carry the $g_{d+1}(T)$ least likely elements. Consequently, the contribution of level $d$ is $\tail_p(g_{d+1}(T))$. Summing over $d$
gives~\eqref{eq:cost}.
\end{proof}

\end{document}